\documentclass[10pt,a4paper]{article}
\usepackage[T1]{fontenc}
\usepackage{lmodern}
\usepackage[margin=2.5cm]{geometry}
\usepackage{amsmath}
\usepackage{amssymb}
\usepackage{graphicx}
\usepackage{xcolor}
\usepackage{subcaption}
\usepackage{siunitx}
\usepackage[version=4]{mhchem}
\usepackage{orcidlink}
\usepackage{url}
\usepackage{hyperref}
\hypersetup{colorlinks=true, linkcolor=blue, citecolor=blue, urlcolor=blue}

\newcommand{\Pe}{\mathrm{Pe}}

\newcommand{\Rey}{\textrm{Re}}
\newcommand{\Reyd}{\textrm{Re}_d}
\newcommand{\orcid}[1]{\,\orcidlink{#1}}

\newcommand{\provenance}{Preprint of an article submitted to \textit{Measurement Science and Technology}. This version has not been peer reviewed.}

\begin{document}

\title{Thermal and aerodynamic interference in dual micro-wire probes for temperature and velocity measurements}

\author{K Ahmad$^{1}$, B Baradel$^1$\orcid{0009-0004-3724-396X}, T Dupuy$^2$, P Combette$^1$, A Giani$^{1,3}$\orcid{0000-0003-0122-0534} and O L\'eon$^{2,*}$\orcid{0000-0002-2865-8037}\\[1.5ex]
  \small $^1$ IES, Univ Montpellier, CNRS, Montpellier, France\\
  \small $^2$ DMPE, ONERA, Universit\'e de Toulouse, 31055 Toulouse, France\\
  \small $^3$ Institut Universitaire de France (IUF)\\
  \small $^*$ Corresponding author: \href{mailto:olivier.leon@onera.fr}{olivier.leon@onera.fr}}
\date{}

\maketitle

\begin{abstract}

Simultaneous measurements of temperature and velocity fluctuations in turbulent flows using closely spaced sensing wires can be corrupted by interference. We characterize three mechanisms that degrade such measurements with a dual micro-wire probe: thermal coupling between the wires, the aerodynamic wake of the upstream wire, and blockage by the sensor body. Combining measurements in a low-turbulence jet with numerical simulations, we cover inter-wire spacings $s$ up to $1000d$ (with $d$ the upstream-wire width), probe inclinations from $-30^\circ$ to $+30^\circ$, and wire Reynolds numbers $\Reyd$ from $0.1$ to $5.0$. We show that thermal coupling is governed by a P\'eclet number based on the wire spacing, $\Pe_s$. Above $\Pe_s \approx 7.2$, the heating of the cold wire remains below \qty{0.05}{\percent} of the hot-wire overheat (\qty{0.1}{\kelvin} here), which gives a minimum-separation criterion. The upstream-wire wake, studied for circular and ribbon-shaped cross-sections, follows the self-similar far-wake law $u_s/u_\infty \propto (x/d)^{-1/2}$ beyond $x/d \approx 50$ for all Reynolds numbers investigated, and the cross-section changes only its amplitude. At $\Reyd=1.0$, the wake reduces the velocity at the downstream wire by about 15\% at $s=100d$ and 5\% at $s=1000d$. Increasing the spacing alone therefore cannot remove this interference without degrading the spatial resolution. In a turbulent boundary layer, flow-angle fluctuations move this persistent wake relative to the downstream wire. This biases the measured statistics, mainly the velocity variance, by several to tens of percent in the logarithmic region, depending on spacing and incidence, in agreement with boundary-layer measurements. Calibrating the probe at a suitable incidence reduces this bias at sufficiently large spacings but does not eliminate it. Finally, the sensor body adds an asymmetric bias of a few percent to the hot-wire angular response, partly reproduced by three-dimensional simulations. Together, these results give a dimensionless criterion to remove thermal coupling and bound the unavoidable errors due to the wake and the sensor body.

\end{abstract}


{\small\itshape\noindent\provenance\par}

\section{Introduction}\label{sec:intro}

Turbulent heat fluxes $\overline{u'_iT'}$ govern mixing and heat transfer in turbulent flows, and they appear as the production term in the budget of temperature variance~\cite{pope_turbulent_2000}, making their accurate characterization central to the study of turbulent transport. Being correlations between velocity and temperature, they cannot be estimated from separate measurements of the two quantities, and their measurement requires simultaneous, spatially coincident sensing of both, with enough spatial and temporal resolution to capture a wide range of turbulent scales.

An established approach combines hot-wire anemometry and cold-wire thermometry to measure the streamwise component of the heat flux $\overline{u^\prime T^\prime}$, using two separate thermo-resistive metallic wires about \qty{1}{\milli\m} long, with diameters between \qty{1}{\micro\m} and \qty{5}{\micro\m}~\cite{hishida_simultaneous_1978, hishida_structure_1979, krishnamoorthy_temperature-dissipation_1987, antonia_correlation_1988, tsuji_characteristics_1988, tsuji_turbulence_1988, vukoslavcevic_testing_2005, xia_high-fidelity_2025}. Their length filters the smallest scales, for both hot~\cite{hutchins_hot-wire_2009} and cold~\cite{wyngaard_spatial_1971, xia_investigation_2022} wires. This limitation is most important in high-Reynolds-number turbulent boundary layers, where the energetic near-wall scales can easily be smaller than the sensor size, which motivates the development of micro-fabricated sensors. Beyond this filtering, integrating both wires on a single probe introduces flow disturbance and mutual thermal interference~\cite{vukoslavcevi_simultaneous_2002}, which can bias the measurements.

Micro-fabrication has produced ribbon-shaped sensing elements \qtyrange{50}{200}{\micro\m} long, around \qty{1}{\micro\meter} wide and about \qty{100}{\nano\meter} thick~\cite{bailey_turbulence_2010, vallikivi_fabrication_2014, baradel_micro_2021, le-the_fabrication_2021}, improving the achievable spatial and temporal resolution~\cite{hutchins_direct_2015}. This route has yielded a family of nanoscale thermal anemometry probes (NSTAPs) with temperature and two-component variants~\cite{kunkel_nstap_2006, fan_nanoscale_2015, fu_xnstap_2019, brunier-coulin_thermal_2023}, and micro-hot-wire probes designed to reduce intrusiveness~\cite{baradel_micro-hot-wire_2024}. A natural next step is therefore to integrate a cold and a hot micro-wire on a single micro-fabricated probe, bringing simultaneous velocity and temperature sensing to the micro-scale. However, the reduction in scale does not remove the interference problem. Placing the two micro-wires close together still produces thermal coupling and an aerodynamic wake interaction, with a relative importance determined by the inter-wire spacing and the probe incidence.

The wire separation $s$ is thus a compromise between spatial resolution and interference. Spatial resolution and accuracy of the $\overline{u^{\prime}T^{\prime}}$ measurement require a separation small compared with the finest scales of the flow, since a larger separation attenuates the small-scale contributions to the correlation.\footnote{This requirement is partly relaxed for a streamwise separation by invoking Taylor's frozen-turbulence hypothesis, which converts the streamwise offset into an equivalent time delay between the two signals when estimating the turbulent heat flux.} The relevant scale depends on the flow: the viscous length based on the friction velocity in wall-bounded turbulence, in terms of which hot-wire resolution is conventionally expressed~\cite{hutchins_hot-wire_2009}, and the Kolmogorov scale in free-shear flows. However, suppressing thermal contamination of the cold wire and escaping the wake of the upstream wire require a larger separation. In practice, this trade-off is usually resolved empirically. Separations are chosen case by case and justified qualitatively as rendering the thermal or aerodynamic influence ``negligible,'' without a systematic study or a practical criterion.

For wake interference, most studies report the ratio of the wire separation $s$ to the diameter of the upstream cold wire, $d_{c}$. This ratio varies considerably, from $s/d_{c}=140$ in the pioneering study of Hishida and Nagano~\cite{hishida_simultaneous_1978}, through $s/d_{c} \approx 650$ in~\cite{antonia_correlation_1988}, to over $800$ in~\cite{krishnamoorthy_temperature-dissipation_1987, tsuji_characteristics_1988}. More recently, Xia et al.~\cite{xia_high-fidelity_2025} tested $s/d_{c}$ from about 470 to 1800, with most of their results obtained at $s/d_{c} \approx 1070$. Such disparities show that no clear criterion exists and that the choice of inter-wire spacing is specific to each probe. Since probe geometry and orientation differ from one study to another, the wake effect must be estimated quantitatively for each configuration.

To the knowledge of the authors, no criterion exists for thermal contamination of the cold wire either. The aerodynamic wake is usually taken to be the dominant interference, but thermal coupling depends on the hot-wire temperature and on the velocity range of the application, and it can become significant at low speed, where conduction dominates heat transfer~\cite{vukoslavcevi_simultaneous_2002}. This again usually leads to an empirical estimate of the ``acceptable'' inter-wire spacing for thermal contamination. As a result, no clear design rule is available for an integrated cold/hot wire probe, starting with the minimum admissible spacing, and the measurement error introduced by these interactions is rarely quantified, especially for the upstream-wire wake.

Beyond these inter-wire interferences, the probe structure itself disturbs the flow. This disturbance depends on the flow angle and becomes a concern when the probe is inclined to the flow or when the flow direction fluctuates, as in turbulent flows. Such effects were characterized long ago for conventional hot-wire probes~\cite{Ko1971, Comte-Bellot1971, adrian_aerodynamic_1984}, and the influence of a multi-wire probe is known to grow as the Reynolds number decreases~\cite{Strohl1973, bottcher_flowfield_1985}. This makes it particularly relevant at the micro-scale, where the flow around the wires is at low Reynolds number. The response of a NSTAP was recently reported to depend on its orientation~\cite{gunady_geometric_2025}. This was attributed to a mismatch between mean and dynamic calibration that amplifies the fluctuating signal without biasing the mean, a mechanism distinct from the mean-velocity blockage by the sensor body examined here. Like the inter-wire interferences above, these directional effects remain largely unquantified for an integrated cold/hot micro-wire probe.

To provide such criteria and quantify the associated errors, we characterize the three interference sources:
\begin{enumerate}
  \item[(I1)] thermal coupling between the two wires;
  \item[(I2)] the aerodynamic wake of the upstream wire;
  \item[(I3)] blockage by the sensor body.
\end{enumerate}
We study each source with an approach adapted to its scale, combining jet-flow experiments and numerical simulations, and we test the wake analysis against measurements in a turbulent boundary layer. Experiments provide the quantities accessible at the probe scale, namely the cold-wire temperature for (I1) and the integrated angular response for (I3). Simulations resolve the fields that measurements cannot reach, in particular the wire-scale wake (I2), as well as the temperature and velocity distributions between and around the wires that are needed for (I1) and (I3). Because the wires are slender and operate at low Reynolds numbers ($\Reyd \leq 5$), well below the onset of wake instabilities, the wire-scale mechanisms (I1, I2) are treated in two dimensions. The sensor body, which reaches much higher Reynolds numbers and can produce a three-dimensional separated flow, requires three-dimensional simulations.

In this work, we show that, for (I1), thermal coupling is governed by a P\'eclet number based on the wire spacing, $\Pe_s$, and that the heating of the cold wire remains below \qty{0.1}{\kelvin} above a critical value $\Pe_s \approx 7.2$ (Section~\ref{sec:thermal}). For (I2), the wakes of wires with circular and ribbon-shaped cross-sections share the same slow, self-similar decay of the velocity deficit, and the cross-section shape changes only its amplitude. As a result, the velocity deficit at the downstream wire remains of order 5\% even at the largest practical spacing examined, $s=1000d$ (Section~\ref{sec:wake:profiles}). In a turbulent boundary layer, the fluctuating flow angle moves this wake relative to the downstream wire, even when the probe is calibrated in place. A first-order analysis based on synthetic turbulence shows that the measured velocity variance is then biased by several percent in the logarithmic region. The bias grows strongly when the probe is inclined at small spacings, and reaches about \qty{50}{\%} in our boundary-layer measurements, which the analysis reproduces (Appendix~\ref{app:validation}). Calibrating the probe at a suitable incidence reduces this bias at sufficiently large spacings but does not eliminate it, and the benefit depends on the sign of the incidence (Section~\ref{sec:wake:on:stats}). For (I3), the present sensor body is found to add an asymmetric component to the angular response, which we isolate and quantify (Section~\ref{sec:body}).

Together, these results distinguish the interference sources that can be removed by design from those that remain in a classical dual-wire arrangement. In air, the critical P\'eclet number corresponds to a minimum spacing of about \qty{150}{\micro\meter} at \qty{1}{\meter\per\second} and \qty{15}{\micro\meter} at \qty{10}{\meter\per\second}, so thermal coupling is easily avoided at the velocities usually encountered in laboratory boundary layers and jets. However, at these spacings the wake still reduces the velocity at the downstream wire by more than 15\%, which makes it the main constraint on the choice of spacing. The wake leaves residual biases on the mean and fluctuating velocity that neither a larger spacing nor a probe incidence can eliminate. Finally, the effect of the sensor body is smaller and becomes noticeable mainly at relatively large inclinations.

\section{Dual-Wire Probe and Methodology}\label{sec:methods}

\subsection{Principle and baseline configuration}\label{sec:principle}

A conventional dual-wire probe for simultaneous velocity and temperature sensing places two circular wires in tandem along the mean flow direction, both normal to it~\cite{hishida_simultaneous_1978, krishnamoorthy_temperature-dissipation_1987, antonia_correlation_1988, tsuji_characteristics_1988, xia_high-fidelity_2025}. The upstream element is a cold wire of sensing length $\ell_\textrm{c}$ and diameter $d_\textrm{c}$, usually operated in constant-current mode at low overheat as a resistance thermometer for temperature fluctuations. The downstream element is a hot wire of sensing length $\ell_\textrm{h}$ and diameter $d_\textrm{h}$, operated in constant-temperature mode at high overheat for velocity fluctuations. The two wires are separated by a streamwise distance $s$. Placing the cold wire upstream keeps it out of the thermal wake advected from the heated wire, and only heat diffusing upstream can reach it, which is the origin of interference (I1). In return, the hot wire lies in the aerodynamic wake of the cold wire, which causes interference (I2).

The wire dimensions follow well-established compromises. The cold-wire diameter is kept small, $d_\textrm{c}\approx\qtyrange{1}{2.5}{\micro\m}$, to limit thermal inertia and preserve the temporal response~\cite{bruun_hot-wire_1995}. The hot-wire diameter is typically larger, $d_\textrm{h}\approx\qtyrange{2.5}{5}{\micro\m}$, to balance resolution against mechanical robustness. To limit end-conduction losses to the prongs, which attenuate the measured fluctuations, large aspect ratios are recommended: $\ell_\textrm{c}/d_\textrm{c} \gtrsim 1000$ for the cold wire~\cite{smits_response_1978, xia_high-fidelity_2025} and $\ell_\textrm{h}/d_\textrm{h} \gtrsim 200$ for the hot wire~\cite{ligrani_spatial_1987, bruun_hot-wire_1995, hutchins_hot-wire_2009}.

We retain this circular two-wire arrangement as the baseline configuration and use it as the reference geometry for the numerical analysis of wire-wake effects. However, micro-fabrication imposes a different cross-section. Planar MEMS processes pattern the sensing element from a thin deposited layer, which produces a flat, ribbon-shaped wire of width $w$ and thickness $t$~\cite{bailey_turbulence_2010, vallikivi_fabrication_2014, baradel_micro_2021}. The two cross-sections differ in drag and heat transfer, and therefore produce different wakes, which are compared in the simulations of Section~\ref{sec:wake}.

The present experiments use this ribbon configuration, based on the micro-hot-wire geometry developed by Baradel {et al.}~\cite{baradel_micro-hot-wire_2024}, in which the platinum sensing element is patterned on a thin silicon-nitride (\ce{SiN_x}) support. The remainder of this section describes the probe, then the experimental setup and procedure, the numerical strategy, and finally the dimensionless numbers used in this work.

\subsection{Probe design and fabrication}\label{sec:design}

\begin{figure}[tp]
  \centering
    \includegraphics{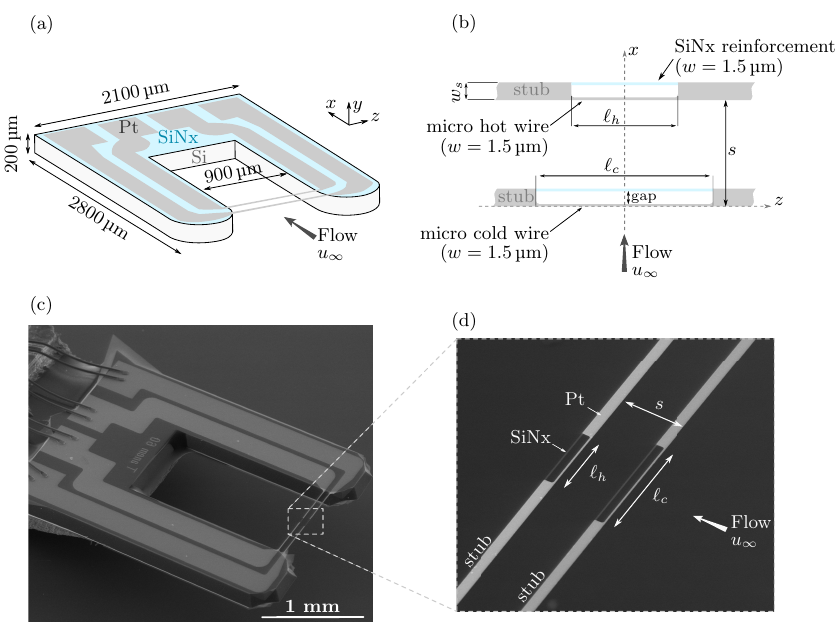}
    \caption{(a) Schematic of the dual micro-wire probe. (b) Top view of the two micro-bridges, with the sensing wires, the stubs, the reinforcement wires and the open gap between sensing and reinforcement wires. (c) Scanning electron microscope (SEM) image of the fabricated probe. (d) SEM close-up of the two micro-wires. The wires have a width $w=\qty{1.5}{\micro\meter}$ and sensing lengths $\ell_\textrm{c}=\qty{100}{\micro\meter}$ and $\ell_\textrm{h}=\qty{60}{\micro\meter}$. The probe shown has an inter-wire spacing $s=\qty{60}{\micro\meter}$.}\label{fig1}
\end{figure}

The fabricated dual-wire probes (Figure~\ref{fig1}(a,c)) integrate two suspended platinum sensing elements (Figure~\ref{fig1}(b,d)), extending the single micro-hot-wire probe of Baradel \textit{et al.}~\cite{baradel_micro-hot-wire_2024} to a two-wire layout for simultaneous temperature and velocity measurement. The upstream element is a cold wire of sensing length $\ell_\textrm{c}=\qty{100}{\micro\meter}$, operated in constant-current mode to measure temperature. The downstream element is a hot wire of sensing length $\ell_\textrm{h}=\qty{60}{\micro\meter}$, operated in constant-temperature mode to measure velocity. Each wire forms the central part of a suspended micro-bridge, \qty{900}{\micro\meter} long, and the parts of the bridge on either side of the sensing length are called stubs. Both wires consist of a \qty{200}{\nano\meter}-thick \ce{Pt} layer on a \qty{200}{\nano\meter}-thick \ce{SiN_x} support, giving a total thickness $t=\qty{400}{\nano\meter}$ and a width $w=\qty{1.5}{\micro\meter}$. Platinum is chosen for its thermal stability and well-characterized thermo-resistive behaviour.

Neither wire satisfies the end-conduction criteria of Section~\ref{sec:principle}. For micro hot wires, previous results suggest that their relevance depends on the sensor design~\cite{baradel_micro-hot-wire_2024}, and for micro cold wires they have not been examined.\footnote{In separate tests in a turbulent flow, the present cold wire gave mean and fluctuating temperatures in agreement with those of a conventional cold-wire probe (Dantec 55P31).} End conduction attenuates the measured fluctuations, whereas the jet measurements of the present study concern mean values only, and are therefore not affected.

As shown in Figure~\ref{fig1}(b,d), each micro-bridge spans \qty{10}{\micro\meter} in the streamwise direction. The \qty{1.5}{\micro\meter}-wide sensing wire occupies the upstream edge of this span, and a structural reinforcement micro-wire runs parallel to it, separated by a \qty{7}{\micro\meter} ($\approx 4.7\,w$) open gap. The reinforcement has the same width as the sensing wire but is made of \ce{SiN_x} alone, \qty{200}{\nano\meter} thick, without the platinum layer. Throughout this work, the sensing-wire width is retained as the characteristic length, $d=w=\qty{1.5}{\micro\meter}$ (Section~\ref{sec:dimensionless}), so that the different geometries simulated in Section~\ref{sec:wake} can be compared on a common basis.

The inter-wire spacing $s$ is the central design variable. Prototypes were fabricated at $s\in\{30,60,90,120,150\}\,\unit{\micro\meter}$, i.e.\ $s/d$ from $20$ to $100$. These values are well below the separations used in most conventional dual-wire probes ($s/d_c$ of several hundred, Section~\ref{sec:intro}), and target the small-spacing range where systematic data are scarcest, in particular for the thermal coupling between the wires and for the near wake of the upstream wire.

Fabrication followed established steps for single micro-wire probes~\cite{baradel_micro_2021, baradel_micro-hot-wire_2024, chamard_simulation_2023}: \ce{SiN_x} deposition on a \ce{Si} wafer, \ce{Pt} deposition, photolithography and reactive-ion etching to define the wires and the stubs, and potassium hydroxide (\ce{KOH}) wet etching of the silicon substrate to release the suspended structure (Figure~\ref{fig1}(c,d)).

\subsection{Experimental setup and procedure}\label{sec:exp}

\begin{figure*}[t!]
  \centering
  \begin{subfigure}[t]{0.48\textwidth}
    \centering
    \includegraphics{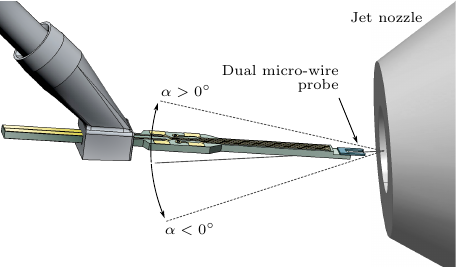}
    \caption{Jet setup and probe mounting.}\label{fig3}
  \end{subfigure}%
  ~
  \begin{subfigure}[t]{0.48\textwidth}
    \centering
    \includegraphics{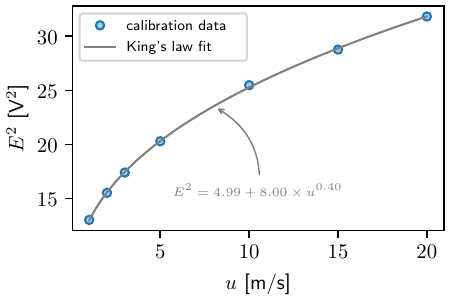}
    \caption{Hot-wire static calibration.}\label{kinglaw}
  \end{subfigure}
  \caption{(a) Jet setup: the probe is mounted at the outlet of a regulated low-turbulence jet on a rotation stage that sets the incidence $\alpha$ relative to the jet axis. (b) Static calibration of the hot wire at the reference incidence $\alpha_0=\qty{-15}{\degree}$, with the King's law fit.}\label{fig:setup}
\end{figure*}

Two setups address the experimentally accessible interference sources: (I1) the thermal coupling between the wires and (I3) the blockage induced by the sensor body. The second setup also provides a measurement of the upstream-wire wake (I2), through its effect on the hot-wire response, against which the wire-scale simulations are validated. The wake itself cannot be resolved experimentally at the wire scale and is otherwise studied numerically (Section~\ref{sec:cfd}).

\subsubsection{Thermal mapping (I1)}\label{sec:thermal-mapping-i1}

The first experiment (Section~\ref{sec:thermal}) characterizes the thermal coupling by measuring the temperature rise of the cold wire caused by the heated wire as a function of spacing and flow velocity. The hot wire is operated in constant-temperature mode at a nominal temperature of \qty{200}{\celsius}, defined from its total resistance. The upstream cold wire is operated in constant-current mode (Keithley 2401A sourcemeter) to record the local temperature. For the fabricated spacings $s=\qtyrange{30}{150}{\micro\meter}$, the dual-wire prototypes of Section~\ref{sec:design} are used, whose spacing is fixed lithographically to sub-micrometre precision. To reach larger separations, an auxiliary arrangement of two independent single-wire sensors~\cite{ahmad_aerothermal_2025} allows the spacing to be varied continuously.

Temperature measurements are taken first in quiescent air, giving a conduction-dominated reference (Section~\ref{sec:quiescent}), and then under forced convection, with the hot wire in the wake of the cold wire (Section~\ref{sec:forced:conv}). The forced-convection flow is produced by a regulated low-turbulence jet (Dantec Flow Unit calibrator) at ambient temperature $T_\infty$, using the setup of Section~\ref{sec:veloc-angul-resp} (Figure~\ref{fig:setup}(a)). Varying the exit velocity $u_\infty$ over \qtyrange{1}{20}{\meter\per\second} spans wire Reynolds numbers $\Reyd$ from $0.1$ to $2.0$.

\subsubsection{Velocity and angular response (I2, I3)}\label{sec:veloc-angul-resp}

The second experiment (Section~\ref{sec:body}) characterizes the angular response of the hot wire. This response contains two contributions, the aerodynamic wake of the upstream cold wire and the blockage induced by the sensor body, and the body contribution is isolated by comparison with the wire-only wake computed in Section~\ref{sec:wake}. As illustrated in Figure~\ref{fig:setup}(a), the dual-wire prototypes are placed at the outlet of the same low-turbulence jet, with the hot wire operated in constant-temperature mode (Dantec StreamLine, 90C10 CTA module) to measure velocity. The cold wire is left unpowered, since its aerodynamic wake, the quantity that matters here, does not depend on whether it is operated. We focus on the prototype with the largest fabricated spacing, $s=\qty{150}{\micro\meter}$ ($s/d=100$), where the wire-wake contribution is smallest and the body contribution is most clearly isolated.

Prior to the measurements, the hot wire is calibrated in the same jet against the exit velocity given by the calibrator, using King's law~\cite{bruun_hot-wire_1995} relating the squared mean output voltage $E^2$ to the mean velocity $u$ (Figure~\ref{fig:setup}(b)). The calibration is carried out at a fixed reference incidence $\alpha_0=\qty{-15}{\degree}$, chosen to limit the bias introduced by the upstream-wire wake during calibration. The jet velocity is then varied as in the thermal experiment, and the probe incidence $\alpha$ is swept with a rotation stage (Newport URS50CPP) from \qtyrange{-30}{+30}{\degree}, yielding the angular response analysed in Section~\ref{sec:body}. The incidence $\alpha$, illustrated in Figure~\ref{fig:setup}(a), is the angle between the flow and the main plane of the probe, counted positive when the flow arrives on the face carrying the wires. Signals are acquired at \qty{50}{\kilo\hertz} over \qty{4}{\s} per operating point with a 24-bit board (NI~9239).

\subsubsection{Experimental uncertainties}\label{sec:uncertainties}

The inter-wire spacing is known to $\pm\qty{0.1}{\micro\meter}$ for the lithographic dual-wire probes, a relative uncertainty below \qty{0.5}{\%} at the smallest spacing, and to about $\pm\qty{30}{\micro\meter}$ for the adjustable two-single-wire arrangement used at the largest separations. The initial probe incidence is set manually to $\pm\ang{0.5}$, and the rotation stage precision is $\pm\ang{0.02}$. Based on the transducer uncertainties of the calibrator, the jet exit velocity is known to within about \qty{2.5}{\%} at \qty{1}{\meter\per\second}, better than \qty{1}{\%} from \qty{5}{\meter\per\second}, and about \qty{0.2}{\%} at \qty{20}{\meter\per\second}. The temperature uncertainty is dominated by the repeatability of the cold-wire reading and is quantified from repeated measurements in Section~\ref{sec:thermal}.

\subsection{Numerical model}\label{sec:cfd}

The interference mechanisms act at two very different scales and are simulated accordingly. The thermal coupling (I1) and the wire wake (I2) develop at the wire scale, where the wire Reynolds number is of order unity or below and the flow is laminar, and are computed in two dimensions. The sensor body (I3) is about three orders of magnitude larger. The flow around it reaches Reynolds numbers of order $10^3$ and can separate, so the body is computed in three dimensions. Both types of simulation use ANSYS Fluent, with the MUSCL scheme for the convective terms, central differencing for the diffusive terms, and second-order interpolation for the pressure. The two-dimensional wake computations were cross-validated against independent runs with a discontinuous-Galerkin finite-element solver, which reproduced the centreline velocity deficit.

\subsubsection{Wire-scale simulations (I1, I2)}\label{sec:wire-scale-simul}

The wire-scale simulations are two-dimensional and steady, and are performed in the plane normal to the wires at mid-span, with $x$ along the flow (Figure~\ref{fig1}(b)). The wires are modelled without the sensor body, which allows a fine mesh and a wide parametric sweep in spacing and cross-section geometry. The wire Reynolds number $\Reyd$ is varied from $0.1$ to $5$, which corresponds to velocities from \qtyrange{1}{50}{\meter\per\second} for $d=\qty{1.5}{\micro\meter}$ in air at ambient conditions. No turbulence is sustained at these values, and the steady laminar incompressible Navier--Stokes equations are solved. Because the wire disturbs the flow far upstream at such low Reynolds numbers, the simulated wires are placed $500d$ downstream of the inlet, which gives clearance-independent results. The lateral boundaries use outflow conditions, leaving the streamlines unconstrained, and their distance, $500d$, was checked by doubling it, with negligible effect on the centreline deficit. The domain extends $2000d$ downstream, far enough to cover the spacings of interest (up to $1000d$). The unstructured grid was refined progressively until the wake deficit and surface heat flux reached mesh-independent values.

For (I2), three cross-sections are considered. A circular wire of diameter $d$ and a ribbon of width $w=d$ are idealized references that isolate the effect of the cross-section, while the ribbon with its reinforcement is the realistic obstacle that determines the interference at the downstream wire in the present experiments.

\subsubsection{Sensor-scale simulations (I3)}\label{sec:sens-scale-simul}

The three-dimensional simulations resolve the sensor body, essentially the two silicon arms that carry the micro-bridges. Because the body is much larger than the wires, its Reynolds number reaches order $10^3$ at the highest velocities, where the flow separates, and the mean flow is computed with the steady $k$--$\omega$ SST turbulence model with a low inlet turbulence intensity. The computational domain is large enough to leave the flow effectively unconfined, with a velocity inlet, a pressure outlet and symmetry conditions on the lateral boundaries. A hybrid unstructured mesh with local refinement and inflation layers is used, refined until the relevant aerodynamic quantities reached mesh-independent values.

\subsection{Dimensionless numbers}\label{sec:dimensionless}

The interference mechanisms are analysed in dimensionless form, so that the results depend on geometry and flow only through a small set of groups and can be transferred beyond the specific probe studied here. The reference length is the sensing-wire width, $d=w=\qty{1.5}{\micro\meter}$ (Section~\ref{sec:design}). With $u_\infty$ the free-stream velocity, $\nu$ the kinematic viscosity and $\kappa$ the thermal diffusivity, the wire Reynolds number is
\begin{equation}
\Reyd=\frac{u_\infty d}{\nu},
\end{equation}
and the thermal coupling between the wires is governed by the separation P\'eclet number
\begin{equation}
\Pe_s=\frac{u_\infty s}{\kappa}=\mathrm{Pr}\,\frac{s}{d}\,\Reyd,
\label{eq:Pes}
\end{equation}
with $\mathrm{Pr}=\nu/\kappa\approx0.7$ the Prandtl number of air and $s/d$ the normalized inter-wire spacing. Fields are normalized as the dimensionless excess temperature and velocity deficit
\begin{equation}
\theta(x)=\frac{T(x)-T_\infty}{T_\mathrm{w}-T_\infty},\qquad
\frac{u_s(x)}{u_\infty}=\frac{u_\infty-u(x)}{u_\infty},
\end{equation}
where $T_\mathrm{w}$ is the nominal hot-wire temperature (Section~\ref{sec:thermal-mapping-i1}) and $u$ the local streamwise velocity. The cross-section enters through its frontal extent, equal to the thickness $t=\qty{400}{\nano\meter}$ for the ribbon at zero incidence and to $d$ for the circular wire, and through the resulting drag. The probe incidence $\alpha$ is measured from the mean flow direction, with the sign convention of Figure~\ref{fig:setup}(a).

Two physical expectations guide the analysis. For the thermal coupling (I1), heat conducts upstream from the hot wire toward the cold wire, while the flow advects it downstream. The ratio of these two transports is the P\'eclet number $\Pe_s$, so the heating of the cold wire should depend on velocity and spacing mainly through $\Pe_s$, and decrease rapidly as it increases (Section~\ref{sec:thermal}). For the wire wake (I2), the centreline deficit far downstream should follow the self-similar law of two-dimensional wakes, $u_s/u_\infty \propto (x/d)^{-1/2}$, whose exponent is the same for laminar and turbulent planar wakes. The cross-section should then change only the amplitude of the deficit, through the drag of the wire (Section~\ref{sec:wake}).

\section{Thermal coupling}\label{sec:thermal}

We examine the thermal coupling between the two wires in two steps. Section~\ref{sec:quiescent} treats the quiescent case, the simplest configuration and the one where the coupling is strongest, and uses it for a first comparison of experiment and simulation. Section~\ref{sec:forced:conv} then adds a flow and derives a criterion for when the thermal interference between the wires can be neglected.

\subsection{Quiescent conditions: conduction dominance}\label{sec:quiescent}

In quiescent conditions the heated wire loses heat almost entirely by conduction. With $d$ as length scale and an overheat $\Delta T=T_\text{w}-T_\infty \approx\qty{180}{\kelvin}$, the Rayleigh number, which compares buoyancy with viscous and thermal diffusion, is $\mathrm{Ra}_d=g\beta\Delta T\,d^3/(\nu\kappa) \approx 10^{-7}$. This is far below unity, so the wire is much too small to drive a buoyant plume in its vicinity. Further away, buoyancy can take over once the Rayleigh number formed with the distance $x$ and the local excess temperature reaches order unity. Here this number grows with $x$, but remains below about $0.15$ over the range of distances considered ($x/d\leq 400$). Heat transfer can therefore be considered conduction-dominated throughout.

In this regime, the temperature field around the heated wire is modelled as that of a uniform line source of length $\ell_h^*$. This effective length need not equal the physical hot-wire length $\ell_h$, because the heat released to the air does not come from the sensing element alone. The stubs are heated both by conduction from the sensing wire and slightly by their own Joule dissipation, and thus extend the source beyond the sensing element. In the plane perpendicular to the wire at mid-length ($z=0$), the steady excess temperature at a distance $x$ is
\begin{equation}
T(x)-T_\infty=\frac{q'}{2\pi k}\,\operatorname{asinh}\!\left(\frac{\ell_h^*}{2x}\right),
\label{eq:line:source}
\end{equation}
where $q'$ is the heat released per unit length and $k$ the thermal conductivity of air. This expression follows from integrating the point-source solution along a finite line~\cite{carslaw_conduction_1959}, and provides a simple model with two unknown parameters, $\ell_h^*$ and $q'$.

\begin{figure}[tp]
    \centering
    \includegraphics{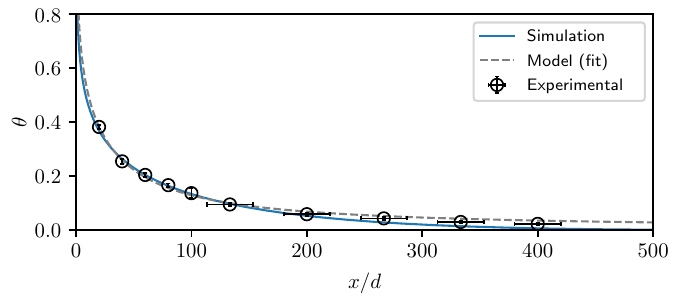}
    \caption{Dimensionless excess temperature $\theta$ around the heated micro-wire in quiescent air, against $x/d$. Experiment (symbols), two-dimensional simulation (solid line), and the line-source model of Eq.~\eqref{eq:line:source} fitted to the measurements (dashed line), with $q^\prime/(2\pi k\Delta T)\approx 0.19$ and $\ell_h^*/d\approx140$. Error bars give the standard deviation of repeated measurements for $\theta$ and the estimated uncertainty for $x/d$.}\label{fig5}
\end{figure}

Figure~\ref{fig5} compares the measurements and the simulation, obtained with the setups of Sections~\ref{sec:thermal-mapping-i1} and~\ref{sec:cfd}, with the model~\eqref{eq:line:source} fitted to the measurements. Each measured point is the mean of about five repeated measurements, whose standard deviation gives the error bars on $\theta$. The uncertainty on the spacing is negligible for the lithographic dual-wire probes ($x/d\leq 100$) and larger for the two-single-wire arrangement used beyond (Section~\ref{sec:uncertainties}).

The agreement between experiment and simulation is very good in the near field ($x/d<200$), and the fitted model reproduces the overall decay well. Beyond $x/d\approx200$, the three results separate slightly, the measurements falling between the two-dimensional simulation and the fitted model. These small differences are consistent with the simplifying assumptions, namely uniform heating and no cold-wire heat sink in the model, and the two-dimensional geometry of the simulation. Since the excess temperature is itself small at these distances, this far-field spread does not affect the assessment of the thermal coupling, and the simulation reproduces the measured distribution well enough to support the analysis that follows.

\subsection{Forced convection: critical P\'eclet criterion}\label{sec:forced:conv}

\begin{figure}[tp]
    \centering
    \includegraphics{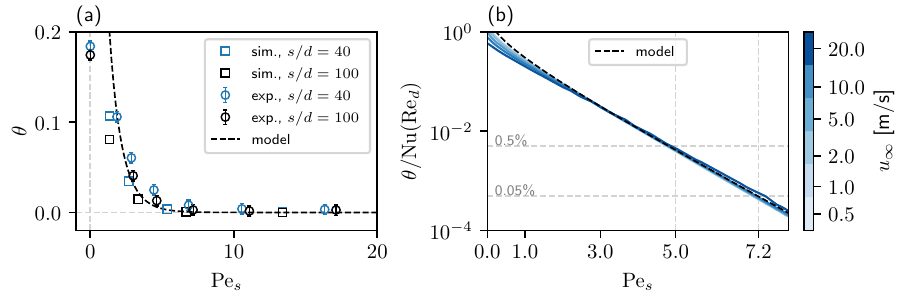}
    \caption{Thermal coupling under forced convection. (a) Cold-wire excess temperature $\theta$ against the separation P\'eclet number $\Pe_s$, at $s/d=40$ and $100$, from experiment and simulation, with the model of Eq.~\eqref{eq:Kmodel} ($\gamma=0.9$, $A=0.47$). (b) Collapse of the simulated excess temperature across velocities and distances, plotted as $\theta/\mathrm{Nu}(\Reyd)$ against $\Pe_s$. For $\textrm{Nu} \approx 1$, $\theta$ falls below $0.05\%$ (\qty{0.1}{\kelvin}) for $\Pe_s\gtrsim7.2$.}\label{fig:PeRe}
\end{figure}

Once a flow is applied, advection sweeps the thermal field of the hot wire downstream, away from the upstream cold wire, and the coupling weakens as the velocity increases. Figure~\ref{fig:PeRe}(a) shows the cold-wire excess temperature $\theta$ at $s/d=40$ and $100$, against the separation P\'eclet number $\Pe_s$ varied through the flow velocity. Experiment and simulation follow the same decreasing trend and collapse reasonably well onto a single curve.

This behaviour can again be captured by a simple model. For steady two-dimensional convection--diffusion in a uniform stream $u_c$ along $x$, the excess temperature $\Delta T=T-T_\infty$ satisfies
\begin{equation}
    u_c\,\frac{\partial \Delta T}{\partial x} = \kappa\,\nabla^2(\Delta T),
\end{equation}
with a line heat source $q'$ at the origin representing the hot wire. The substitution $\Delta T=e^{u_c x/2\kappa}\varphi$~\cite{carslaw_conduction_1959} removes the advection term and leaves the modified Helmholtz equation
\begin{equation}
    \nabla^2\varphi = \left(\frac{u_c}{2\kappa}\right)^2\varphi,
\end{equation}
whose radially symmetric solution is $\varphi=C\,K_0\!\left(u_c r/2\kappa\right)$, with $r$ the distance from the source, $K_0$ the modified Bessel function of the second kind, and $C=q'/(2\pi k)$ fixed by the source strength as $r\to0$. Evaluated at the cold-wire location, upstream of the source at $x=-s$ (so that $r=s$), and writing the inter-wire convection velocity as a fraction of the free stream, $u_c=\gamma\,u_\infty$, this gives
\begin{equation}
    \Delta T(s) = \frac{q'}{2\pi k}\,e^{-\gamma\,\Pe_s/2}\,K_0\!\left(\gamma\,\Pe_s/2\right).
\end{equation}

Under constant-temperature operation the hot-wire overheat is fixed, so its heat loss per unit length rises with velocity following King's law, $q'\propto \mathrm{Nu}(\Reyd)\,(T_\mathrm{w}- T_\infty)$. Normalizing the excess temperature as $\theta=(T(s)-T_\infty)/(T_\mathrm{w}-T_\infty)$, the overheat cancels and the model reduces to
\begin{equation}
    \frac{\theta(s)}{\mathrm{Nu}(\Reyd)} = A\,e^{-\gamma\,\Pe_s/2}\,K_0\!\left(\gamma\,\Pe_s/2 \right) = f(\Pe_s),
    \label{eq:Kmodel}
\end{equation}
where $A$ is a constant fitted to the simulations below. The cold-wire excess temperature therefore depends not on $\Pe_s$ alone, as Figure~\ref{fig:PeRe}(a) first suggests, but also on $\Reyd$ through the Nusselt number. This second dependence is much weaker than the exponential decay with $\Pe_s$. Over the present range, $\mathrm{Nu}$ increases from about $0.6$ at $\Reyd=0.1$ to $2.5$ at $\Reyd=5$, whereas $\theta$ varies by several orders of magnitude with $\Pe_s$. The model is shown in Figure~\ref{fig:PeRe}(a) with $\gamma=0.9$ and reproduces the data well. A value of $\gamma$ below unity is consistent with a reduced convection velocity between the wires, where the flow is slowed by the wake of the upstream cold wire (Section~\ref{sec:wake}).

The model is expected to depart from the data at low $\Pe_s$. It treats the hot wire as a two-dimensional line source, which is valid only while the thermal length $2\kappa/u_c$ remains smaller than the source length. When $\Pe_s$ is of order unity or smaller, this no longer holds and the field becomes three-dimensional. The two-dimensional solution, in which $K_0$ diverges logarithmically as its argument tends to zero, then overestimates the coupling, whereas the finite-length source model of Section~\ref{sec:quiescent} gives a finite temperature in the quiescent case. The model is therefore restricted to $\Pe_s\gtrsim1$, well below the range relevant for the criterion ($\Pe_s\approx5$--$7$).

To turn this into a usable design criterion, we collapse a set of simulations. Streamwise temperature profiles upstream of the hot wire are extracted from the runs at the largest separation available in this thermal configuration, $s/d=333$, and recast in the variables above, with the distance to the hot wire in place of $s$. As shown in Figure~\ref{fig:PeRe}(b), the data collapse onto the model curve for all velocities and distances with $\Pe_s\gtrsim1$, with $\mathrm{Nu}=0.3+\sqrt{\Reyd}$, $\gamma=0.9$ and $A=0.47$.

The quantity that matters for a measurement is the excess temperature of the cold wire, $\Delta T_\text{cold}=\theta\,(T_\mathrm{w}-T_\infty)$, since it is the bias added to the flow temperature that the cold wire is meant to resolve. With $T_\mathrm{w}\approx \qty{200}{\celsius}$ and an ambient temperature of \qty{20}{\celsius}, $T_\mathrm{w}-T_\infty\approx \qty{180}{\kelvin}$, so even a small $\theta$ gives a significant bias. A value $\theta=\qty{1}{\%}$ already corresponds to about \qty{1.8}{\kelvin}, which can be comparable to or larger than the temperature fluctuations of interest. A meaningful criterion is therefore obtained by fixing a tolerance on the absolute bias, $\Delta T_\text{cold}<\Delta T_\text{tol}$, which gives $\theta<\Delta T_\text{tol}/(T_\mathrm{w}-T_\infty)$ and the corresponding critical $\Pe_s$ from Figure~\ref{fig:PeRe}(b) or Eq.~\eqref{eq:Kmodel}. Because $\theta$ decays nearly exponentially with $\Pe_s$, tightening the tolerance raises the required $\Pe_s$ only slowly. For $\mathrm{Nu}\approx1$, that is $\Reyd\approx0.5$, a tolerance $\Delta T_\text{tol}=\qty{1}{\kelvin}$ ($\theta\approx\qty{0.5}{\%}$) gives $\Pe_s\approx5$, while a stricter $\Delta T_\text{tol}=\qty{0.1}{\kelvin}$ ($\theta\approx\qty{0.05}{\%}$) gives $\Pe_s\approx7.2$. Adopting the stricter tolerance, the minimum separation in air is about \qty{150}{\micro\meter} at $u_\infty=\qty{1}{\meter\per\second}$ and \qty{15}{\micro\meter} at $u_\infty=\qty{10}{\meter\per\second}$.

\section{Wire wake interference}\label{sec:wake}
\subsection{Near-field wire wake}\label{sec:wake:near}

\begin{figure}[tp]
  \centering
  \includegraphics{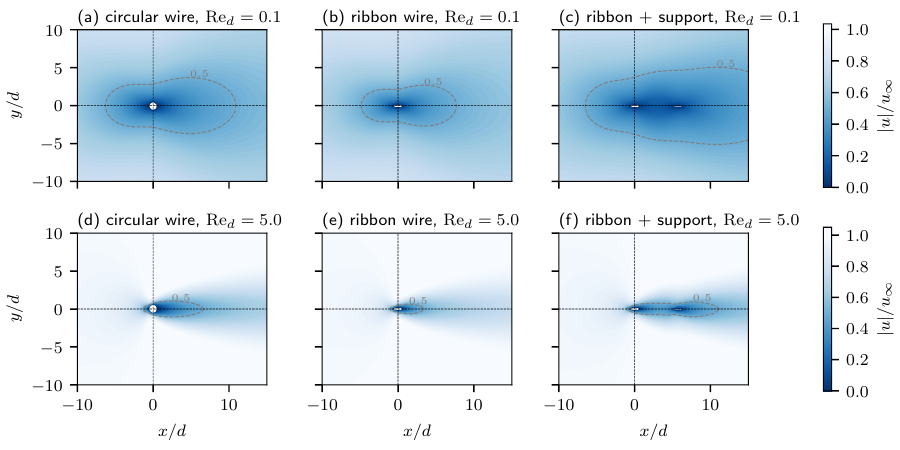}
  \caption{Near wake of the upstream wire for three cross-sections (circular, ribbon-shaped, and ribbon with reinforcement) at two wire Reynolds numbers, $\Reyd=0.1$ and $5.0$. Colour shows the velocity magnitude normalized by the free stream, $|u|/u_\infty$.}\label{fig:near:wake}
\end{figure}

We now turn to the aerodynamic interference between the two wires, that is, the effect of the upstream cold-wire wake on the velocity seen by the downstream hot wire. The analysis rests on the two-dimensional simulations of the upstream wire alone described in Section~\ref{sec:wire-scale-simul}, for three cross-sections, a circular cylinder, a bare ribbon and a ribbon with its downstream reinforcement. The last is the geometry that the fabricated sensor presents to the flow (Section~\ref{sec:design}), while the first two isolate the role of the cross-section. The figures of this section show results at $\Reyd=0.1$, $1.0$ and $5.0$, that is free-stream velocities of about \qtylist{1;10;50}{\meter\per\second} in air.

Figure~\ref{fig:near:wake} shows the velocity field close to each wire. At a given Reynolds number, the bare ribbon disturbs a noticeably smaller region than the circular wire of equal width, as expected from its smaller frontal extent and drag. Adding the reinforcement reverses this. Although the reinforcement is thinner than the sensing wire and lies in its near wake, the combined obstacle disturbs a wider region than either the circular or the bare-ribbon wire. At these low Reynolds numbers, the flow responds to the overall size of the obstacle, about \qty{10}{\micro\meter} along the flow, rather than to its thickness. Increasing the Reynolds number contracts the wake in every case.

This near-field view shows that the reinforcement, and not the sensing wire alone, determines the wake seen by the hot wire. Section~\ref{sec:wake:profiles} quantifies the resulting velocity deficit at the separations of interest.

\begin{figure}[tp]
  \centering
  \includegraphics{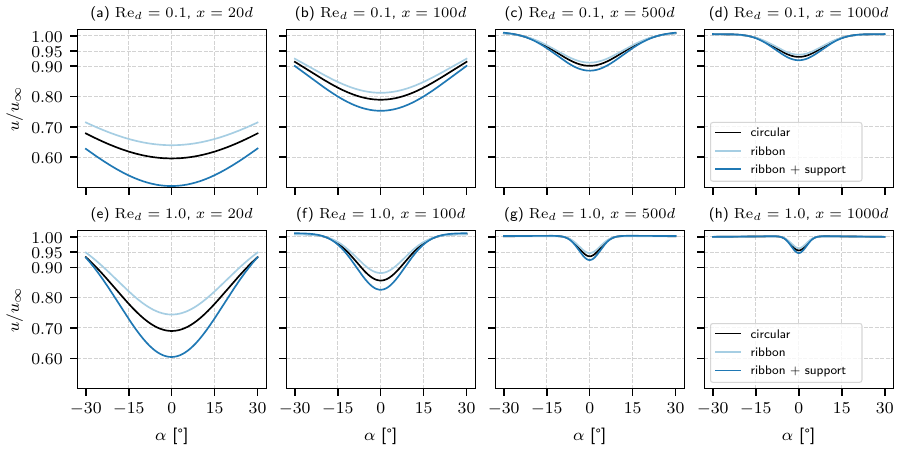}
  \caption{Wake velocity profiles $u/u_\infty$ against the incidence $\alpha$, for the three cross-sections of Figure~\ref{fig:near:wake}, sampled at the position of the downstream hot wire, for $x/d\in\{20,100,500,1000\}$ (columns) and $\Reyd\in\{0.1,1.0\}$ (rows).}\label{fig:profiles}
\end{figure}

\subsection{Velocity deficit}\label{sec:wake:profiles}

To quantify the interference at the separations of interest, we incline the upstream wire over incidences $\alpha$ from $-30^\circ$ to $+30^\circ$ and record the streamwise velocity at the location where the downstream wire would sit. Figure~\ref{fig:profiles} shows these profiles for the three geometries, at Reynolds numbers $\Reyd=0.1$ and $1.0$ (rows) and downstream positions $x/d=20$, $100$, $500$ and $1000$ (columns).

Each profile reaches a minimum at $\alpha=0^\circ$, where the downstream wire sits directly behind the upstream wire in the wake core and the deficit is largest. The velocity recovers toward $u_\infty$ as the wire moves off-axis and leaves the wake. The profiles are symmetric about $\alpha=0^\circ$. With only the upstream wire present, the interference depends on geometric alignment alone, so inclining the wire by $+\alpha$ or $-\alpha$ gives mirror-image configurations. This symmetry is specific to the idealized wire-only case, and the asymmetry seen later in the measured angular response (Section~\ref{sec:body}) therefore originates from the sensor body. The wake contributes only to the symmetric part of the directional response of the probe.

Figure~\ref{fig:profiles} also shows that the deficit weakens as the separation increases, but remains significant across the whole range. At $\Reyd=1.0$, the centreline velocity is about $0.85\,u_\infty$ at $x/d=100$, a \qty{15}{\%} deficit, and recovers only to about $0.95\,u_\infty$ at $x/d=1000$, a \qty{5}{\%} deficit that is still not negligible. A tenfold increase in separation reduces the deficit by only a factor of about three, consistent with the self-similar $x^{-1/2}$ decay of a two-dimensional laminar wake. The angular half-width of the wake decreases with distance, from roughly $\pm20^\circ$ at $x/d=100$ to about $\pm8^\circ$ at $x/d=1000$, although its physical width grows. Even at $x/d=1000$, it remains much larger than the alignment tolerance of the probe, so a nominally aligned hot wire sits in the wake core, where the deficit is largest. Increasing the spacing attenuates the interference but does not remove it.

The Reynolds number also has a clear effect. A lower value strengthens and broadens the wake, consistent with the near-field view of Figure~\ref{fig:near:wake} and with the higher drag coefficient of the wire at low Reynolds number. At $\Reyd=0.1$, the deficit reaches about \qty{20}{\%} at $x/d=100$ and remains near \qty{7}{\%} at $x/d=1000$, exceeding the $\Reyd=1.0$ values at every separation and extending over a wider angular range.

Figure~\ref{fig:profiles} finally shows how the cross-section determines the amplitude of the deficit. As expected, the bare ribbon gives a slightly smaller deficit than the circular wire of equal width, whereas the ribbon with its reinforcement gives the largest. These differences are most pronounced at small $x/d$ and diminish in absolute terms as the deficit decays with separation.

\begin{figure}[tp]
  \centering
  \includegraphics{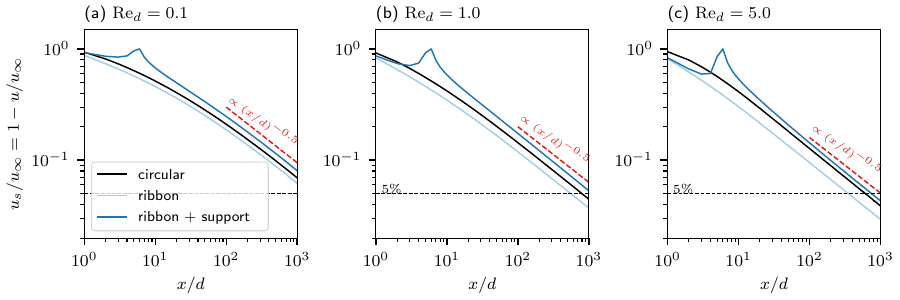}
  \caption{Centreline velocity deficit $u_s/u_\infty$ against $x/d$ (log--log axes), for the three cross-sections at (a) $\Reyd=0.1$, (b) $\Reyd=1.0$ and (c) $\Reyd=5.0$. Dashed lines show the self-similar $(x/d)^{-1/2}$ law.}\label{fig:deficit}
\end{figure}

To analyse the decay further, Figure~\ref{fig:deficit} plots the centreline deficit against $x/d$ on logarithmic axes, one panel per Reynolds number. For $x/d\gtrsim50$, the deficit follows the self-similar $(x/d)^{-1/2}$ law (dashed lines) for every geometry and Reynolds number, as anticipated in Section~\ref{sec:dimensionless}. The cross-sections differ only by a vertical offset. The geometry thus determines the amplitude of the deficit, through the drag of the wire, while the decay exponent is unchanged.

The practical consequence for velocity measurements depends on how the downstream wire is calibrated. If it is calibrated outside the upstream wake and then placed within it for dual-wire operation, the wake deficit biases its reading directly, and Figure~\ref{fig:deficit} gives the resulting mean-velocity error as a function of separation. If instead it is calibrated in place, inside the wake and in its final position relative to the upstream wire, the mean deficit is largely absorbed into the calibration. In a turbulent flow, however, the fluctuations of the flow angle move the wake relative to the hot wire and still bias the measured velocity statistics, mainly the variance and to a lesser extent the mean (Section~\ref{sec:wake:on:stats}).

For a wire calibrated outside the wake, the centreline deficit falls below \qty{5}{\%} only beyond $x/d\approx1000$ at $\Reyd=1.0$, and beyond $x/d\approx700$ at $\Reyd=5.0$. At the smaller spacings preferred for spatial resolution, the bias is larger. Since the inter-wire spacing is kept as small as possible in practice, and $1000d$ is already a large separation, a residual bias of a few percent on the mean velocity is hard to avoid with dual-wire probes of this type. These values are an upper bound, since they come from laminar simulations, and turbulence spreads the wake on average, which lowers the mean deficit.

\subsection{Wake effect on velocity measurements in a TBL}\label{sec:wake:on:stats}

We now use the wake profiles of Section~\ref{sec:wake:profiles} to estimate how the upstream wake affects the velocity statistics measured by the downstream wire in a turbulent boundary layer (TBL). In a TBL, the instantaneous flow angle fluctuates, so the downstream wire samples the upstream wake at a continuously varying incidence. Through the angular profiles of Figure~\ref{fig:profiles}, these angle fluctuations produce fluctuations of the measured velocity, and hence a bias on both its mean and its variance.

\begin{figure}[tp]
    \centering
    \includegraphics{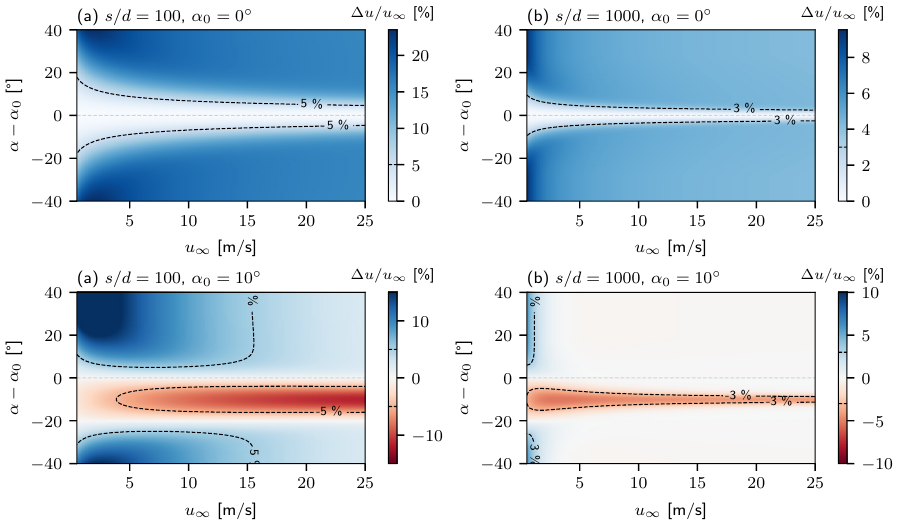}
    \caption{Maps of the relative streamwise velocity bias $\Delta u/u_\infty$ of a hot wire placed downstream of a cold wire, against the upstream velocity $u_\infty$ and the probe incidence $\alpha$, for separations $s/d\in\{100,1000\}$ and calibration angles $\alpha_0\in\{\qty{0}{\degree},\qty{10}{\degree}\}$. The maps are computed from the two-dimensional wake simulations of Section~\ref{sec:wake} for the circular cross-section.}\label{fig:wake:calibration}
\end{figure}

We consider four configurations, combining two separations $s/d\in\{100,1000\}$ with two calibration angles $\alpha_0\in\{\qty{0}{\degree},\qty{10}{\degree}\}$. For each of them, the wake simulations of Section~\ref{sec:wake}, run on a fine grid of velocities and incidences, give the velocity bias $\Delta u=u_\text{meas}-u_\infty$ that the downstream wire would report as a function of the upstream velocity $u_\infty$ and the incidence $\alpha$. The wire is calibrated at $\alpha_0$, so that $\Delta u=0$ at $\alpha=\alpha_0$ by construction. Figure~\ref{fig:wake:calibration} shows the resulting maps, where the imprint of the wake is clear. We show the circular cross-section, whose wake profiles in Figure~\ref{fig:profiles} lie between those of the two other geometries. The same analysis applied to the cross-section of the fabricated wires, a ribbon with reinforcement, gives very similar results.

At zero calibration angle (first row), each map shows a symmetric valley of near-zero bias centred on $\alpha=\qty{0}{\degree}$, elongated along $u_\infty$ and narrowing as the separation increases. An excursion of a few degrees out of this valley is enough to produce a positive bias of a few percent, since the wire then leaves the low-velocity core and reads a higher velocity. At $\alpha_0=\qty{10}{\degree}$ (second row), the wire is calibrated off-axis, and the wake now appears as an elongated band of negative bias, of a few percent, reached for excursions toward angles below $\alpha_{0}$.

These maps let us propagate the turbulent fluctuations onto the measured statistics. Representative TBL fluctuations are generated synthetically following~\cite{baradel_micro-hot-wire_2024}, from the DNS of~\cite{schlatter_assessment_2010} at friction Reynolds number $\Rey_\tau=1145$. The DNS statistics are converted to physical units with a friction velocity $u_\tau=\qty{1}{\meter\per\second}$, which corresponds to the experiment of Appendix~\ref{app:validation}. At each wall-normal position $y^+$, a two-component signal $(u_i,v_i)^\mathrm{T}$ is drawn as $\num{2e5}$ samples from a bivariate normal distribution of mean $(U,0)^\mathrm{T}$ and covariance built from the DNS values of $\overline{u^{\prime2}}$, $\overline{v^{\prime2}}$ and $\overline{u'v'}$. For each sample, we compute the instantaneous velocity magnitude and flow angle, read the corresponding bias from the map, and accumulate the statistics of the velocity that the downstream wire would measure.

These estimates rest on two assumptions. First, the synthetic signal matches only the first two moments of the DNS. It is Gaussian and does not reproduce the higher-order statistics of the real fluctuations, so the analysis gives a first-order estimate of the bias. Second, the bias maps are built from the steady laminar wake of Section~\ref{sec:wake}, sampled angle by angle. The wake is thus treated as quasi-steady relative to the angle fluctuations, and the analysis captures the effect of sampling a fixed wake at a fluctuating angle, without the turbulent distortion of the wake itself.

\begin{figure}[tp]
    \centering
    \includegraphics{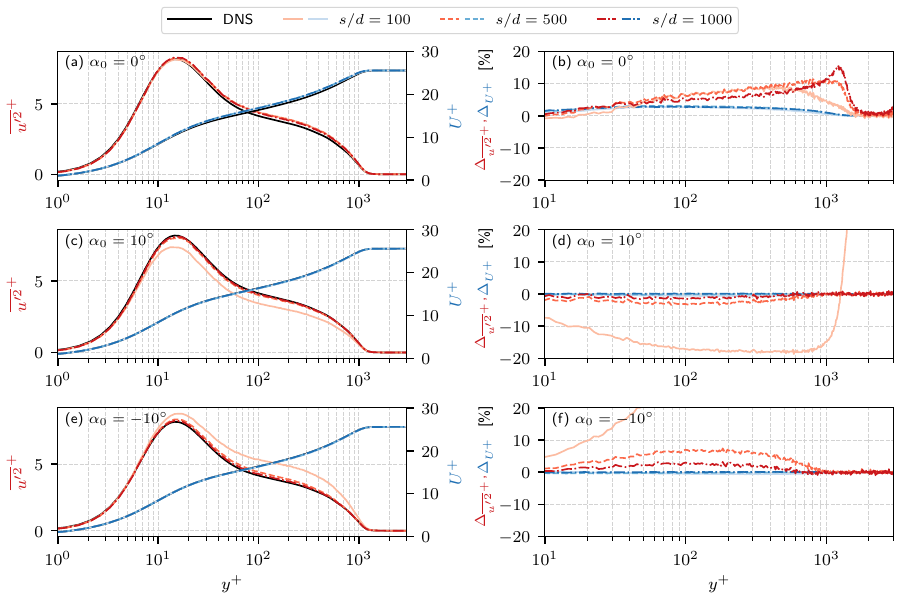}
    \caption{Effect of the upstream-wire wake on the velocity statistics measured by the downstream wire in a synthetic TBL, for $s/d\in\{100,500,1000\}$ and calibration and operating incidences $\alpha_0\in\{\qty{0}{\degree},+\qty{10}{\degree},-\qty{10}{\degree}\}$ (rows). Left: mean velocity $U^+$ and streamwise variance $\overline{u'^2}^{\,+}$ against $y^+$, with the DNS of~\cite{schlatter_assessment_2010} at $\Rey_\tau=1145$ as reference (solid black line). Right: relative error with respect to the DNS.}\label{fig:wake:effect:tbl}
\end{figure}

Figure~\ref{fig:wake:effect:tbl} presents the results of this synthetic analysis. At $\alpha_0=\qty{0}{\degree}$, the flow-angle fluctuations produce a positive bias of about \qty{3}{\%} on the mean streamwise velocity in the logarithmic region, for all three separations. More importantly, a positive variance bias of \qtyrange{5}{10}{\%} appears in this region, comparable across the three spacings, including the closest, $s/d=100$. The largest separation tends to give a slightly lower bias, but not decisively.

This is consistent with the measurements of~\cite{xia_high-fidelity_2025}, who operated a two-wire probe of circular cross-section in a TBL at separations from about $500d$ to $1800d$ (their appendix). They reported errors of about \qty{4}{\%} on the velocity rms in the logarithmic region, that is, about \qty{8}{\%} on the variance, and still about \qty{6}{\%} on the variance at their largest separation. These values agree with the present estimates and show that the wake bias persists at separations well beyond those of the present probes.

Appendix~\ref{app:validation} gives a more direct check against measurements with one of the present dual micro-wire probes. A probe of separation $s=\qty{120}{\micro\meter}$ ($s/d=80$) was operated in a TBL with only the downstream hot wire active, at a mounting angle $\alpha_0\approx\qty{-3.5}{\degree}$ fixed by the assembly. The bias of the measured profiles relative to the DNS of~\cite{schlatter_assessment_2010}, at a nearly matched friction Reynolds number $\Rey_{\tau}\approx1145$, is compared with the model prediction for the same separation and angle, computed with the cross-section of the fabricated wires. The model reproduces the measured variance bias closely through the logarithmic region, and both show only a small bias on the mean. This measurement supports the proposed mechanism, in which flow-angle fluctuations mainly bias the variance, and indicates that the synthetic analysis captures its magnitude.

One way to reduce this bias is to incline the probe, so that the downstream wire sits further from the wake core. In a boundary layer, the probe is mounted with its wires facing the wall, as in Appendix~\ref{app:validation}, so that a positive incidence brings the downstream wire closer to the wall than the upstream cold wire. As the second row of Figure~\ref{fig:wake:effect:tbl} shows, a calibration and operating angle $\alpha_0=+\qty{10}{\degree}$ helps, provided the separation is large enough, here from $500d$. A slight negative variance bias of about \qty{-3}{\%} remains at $s/d=500$, reduced to \qty{-1}{\%} at $s/d=1000$, and no meaningful bias is left on the mean velocity. At the closest spacing, $s/d=100$, the same inclination increases the variance bias, which reaches about \qty{-20}{\%}. The wake there extends over about $\pm20^\circ$, so the wire sits on its flank, where the velocity varies most rapidly with the angle. This positive-pitch configuration also has a practical cost. The sensor body, which extends further downstream, comes even closer to the wall and reaches it first, which raises the minimum wall-normal distance accessible when probing a TBL.

A negative incidence of \qty{-10}{\degree}, more convenient experimentally for the same reason, does not give the same benefit, as the last row of Figure~\ref{fig:wake:effect:tbl} shows. The variance bias is larger, about $+\qty{8}{\%}$ at $s/d=500$ and $+\qty{3}{\%}$ at $s/d=1000$, and it exceeds $+\qty{20}{\%}$ at $s/d=100$. The two incidences differ because, in a TBL, the flow-angle fluctuations are correlated with the streamwise velocity fluctuations, as expressed by the negative Reynolds shear stress $\overline{u'v'}$. At $\alpha_0>0$, the downstream wire lies closer to the wall than the upstream wire, and the wake reaches it mainly during sweeps, when the flow is directed toward the wall and $u'>0$. The lower velocity read in the wake then reduces the measured fluctuations. At $\alpha_0<0$, the wake reaches the wire mainly during ejections, when $u'<0$, and amplifies them.

A larger inclination would in principle move the downstream wire clear of the wake. This requires an inclination exceeding the wake half-width, about $20^\circ$ at $s/d=100$ and $8^\circ$ at $s/d=1000$ for $\Reyd\approx1.0$, plus the flow-angle excursions, whose root-mean-square value in the logarithmic region is a few degrees. An inclination of order $30^\circ$ at the closest spacing, or $20^\circ$ at the largest, would therefore keep the wire outside the wake almost at all times. We do not pursue this route, because inclining the probe offsets the two wires normal to the flow by $s\sin\alpha_0$, which degrades the spatial coincidence that the dual-wire arrangement is meant to provide. The offset remains small at the closest spacing but reaches tens of wall units at the largest. Large inclinations would also increase the interference of the sensor body (Section~\ref{sec:body}). Moderate inclinations, of the order examined here, therefore remain the practical compromise.

\section{Body-induced asymmetry and comparison with experiment}\label{sec:body}

\begin{figure}[tp]
    \centering
    \includegraphics{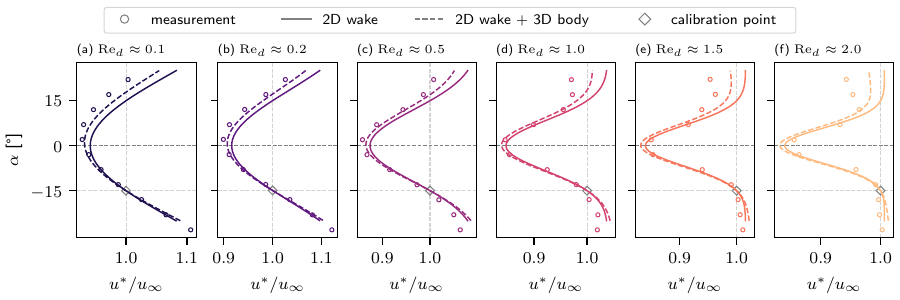}
    \caption{Velocity $u^*/u_\infty$ measured by the hot wire of a dual-wire probe with $s/d=100$ (symbols), against the incidence $\alpha$, compared with the 2D wake profiles of the ribbon with reinforcement (Section~\ref{sec:wake}, solid lines) and with the same profiles corrected for the body effect of Figure~\ref{fig:bias:body} (dashed lines). All results are referred to a calibration at $\alpha_0=\qty{-15}{\degree}$.}\label{fig:meas:wake}
\end{figure}

Section~\ref{sec:wake} studied the wire wake in idealized configurations. We now compare this analysis with the angular-response measurements of Section~\ref{sec:veloc-angul-resp}, and the comparison brings out a third contribution, the disturbance caused by the sensor body itself.

The measurements presented here use a single dual-wire probe, with $s=\qty{150}{\micro\meter}$ ($s/d=100$). The incidence is swept from $-30^\circ$ to $+30^\circ$, and the velocity is varied to cover $\Reyd$ from $0.1$ to $2.0$. The hot wire is calibrated at a fixed incidence $\alpha_0=-15^\circ$ (Section~\ref{sec:veloc-angul-resp}), and we denote by $u^{*}$ the velocity it reports. By construction, $u^{*}/u_\infty=1$ at $\alpha=\alpha_0$. The calibration absorbs the wake deficit at $\alpha_0$, so each profile is referred to its value at the calibration angle. Figure~\ref{fig:meas:wake} shows the results as symbols.

The measurements clearly capture the upstream-wire wake, with the velocity minimum at $\alpha=0^\circ$, where the hot wire sits in the wake core. They agree well with the 2D wake profiles computed for the cross-section of the fabricated wires, the ribbon with reinforcement of Section~\ref{sec:wake} (solid lines), referred to the same calibration angle $\alpha_0$ for a direct comparison. In the wake core, and for $\Reyd>0.5$, the agreement is within \qty{1}{\%}, which supports the relevance of the 2D simulations. Two systematic discrepancies remain. First, the measured profiles are asymmetric about $\alpha=0^\circ$, most visibly at low Reynolds number, whereas the wire-only wake is symmetric by construction (Section~\ref{sec:wake:profiles}). Second, outside the wake, the measured velocity is lower than the 2D prediction, and the difference grows on the positive-incidence side and at the highest Reynolds numbers. Neither feature can come from the wire-only wake, which points to the sensor body as their origin.

\begin{figure}[tp]
    \centering
    \includegraphics{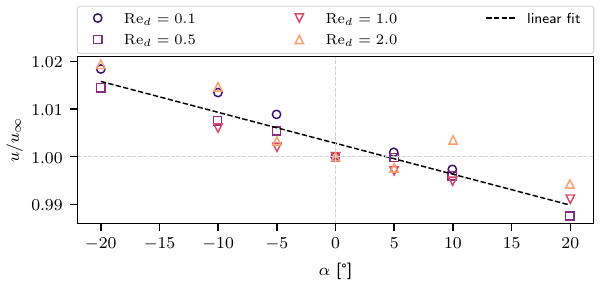}
    \caption{Streamwise velocity $u/u_\infty$ at the hot-wire position of a probe with $s/d=100$, from the 3D RANS simulations of the probe body alone, against the incidence $\alpha$, for $\Reyd$ from $0.1$ to $2.0$. The dashed line is a linear fit.}\label{fig:bias:body}
\end{figure}

To test this hypothesis, we use the 3D RANS simulations of the probe body (Section~\ref{sec:cfd}). From runs at incidences between $-20^\circ$ and $+20^\circ$, we extract the streamwise velocity $u$ at the hot-wire position for $s/d=100$, in the absence of the wires. This gives a first-order estimate of how the body perturbs the measurement, within the limitations of this model. Figure~\ref{fig:bias:body} shows the resulting ratio $u/u_\infty$ against incidence, for $\Reyd$ from $0.1$ to $2.0$. The body produces an asymmetric velocity bias that varies almost monotonically with incidence. It is positive at negative incidence, reaching about \qty{2}{\%} at $\alpha=-20^\circ$, and negative at positive incidence, about \qty{-1}{\%} at $\alpha=20^\circ$. A linear fit, shown in the figure, captures this trend to first order. This asymmetry follows from the geometry of the probe. The wires lie on the top surface of the silicon arms, so the probe is not symmetric about the plane of the wires, and the flow around the arms differs between positive and negative incidences.

We then combine this body bias with the 2D wire-only wake, assuming that the two effects add linearly to first order. Since the calibration at $\alpha_0$ already absorbs the body bias at that angle, the linear fit is shifted to vanish at $\alpha_0$ before being added to the 2D wake profiles. Figure~\ref{fig:meas:wake} shows the corrected profiles $u^{*}$ as dashed lines. They tilt in the direction of the measurements and recover part of the measured asymmetry, most clearly at low Reynolds number. The 3D simulations thus reproduce the sign of the body effect and part of its magnitude.

The agreement is less complete at the largest incidences and highest Reynolds numbers, where the measured velocity outside the wake is not fully recovered. The simulated body bias depends little on $\Reyd$, and a single linear fit describes it for all Reynolds numbers, whereas the measured offset grows with $\Reyd$. A probable cause is the separated flow around the body under these conditions, which the steady simulations do not capture. Refining the 3D simulations could improve this agreement, but lies outside the scope of this study, whose aim is to identify the origin of the measured asymmetry. The comparison identifies the sensor body as the source of the departure of the measurements from the symmetric wire-only wake. The body introduces a velocity bias of a few percent, asymmetric in incidence and growing away from the calibration angle.

\section{Conclusion}\label{sec:conclusion}

We have characterized the interference that limits simultaneous velocity and temperature measurements with a closely spaced dual micro-wire probe. Three mechanisms were analysed, thermal coupling between the wires (I1), the aerodynamic wake of the upstream wire (I2) and the disturbance of the sensor body (I3), each with an approach adapted to its scale.

Thermal coupling is the easiest mechanism to address. The normalized excess temperature reaching the cold wire collapses onto a single function of the separation P\'eclet number $\Pe_s$. The coupling falls below \qty{0.1}{\kelvin} for $\Pe_s\gtrsim7.2$, for the nominal overheat of \qty{180}{\kelvin}. Since the decay is nearly exponential in $\Pe_s$, a tenfold stricter tolerance, from \qty{1}{\kelvin} to \qty{0.1}{\kelvin}, raises the critical P\'eclet number only from about $5$ to $7.2$, so a conservative criterion is easy to meet. In air, this criterion gives a minimum separation of about \qty{150}{\micro\meter} at \qty{1}{\meter\per\second} and \qty{15}{\micro\meter} at \qty{10}{\meter\per\second}, independently of the wire diameter, and it can be used directly for probe design.

The wire wake leaves a residual bias that spacing alone cannot remove, particularly when spatial resolution calls for small spacings. The 2D simulations show that the centreline deficit follows the self-similar $(x/d)^{-1/2}$ law beyond $x/d\approx50$, so the interference decays only slowly with separation. For a wire calibrated outside the wake, the mean-velocity bias still reaches about \qty{5}{\%} at $s=1000d$. The cross-section changes the amplitude of the deficit, while the decay exponent is unchanged.

Calibrating the wire in place absorbs the mean deficit, but in a turbulent boundary layer the fluctuating flow angle moves the wake relative to the downstream wire and still biases the statistics. A synthetic first-order analysis, consistent with recent experimental reports, gives a variance bias of \qtyrange{5}{10}{\%} in the logarithmic region at zero incidence, larger than the mean bias and barely reduced by increasing the separation. Our own boundary-layer measurements, at a small spacing and a slight negative incidence, show a variance bias of about \qty{50}{\%}, which the same analysis reproduces (Appendix~\ref{app:validation}). Calibrating the probe at incidence helps, but the two signs differ, because the flow-angle fluctuations are correlated with the streamwise velocity fluctuations. A positive inclination of \qty{10}{\degree} reduces the variance bias to about \qty{3}{\%} or less from $s/d=500$, whereas the opposite inclination brings no such improvement. At the closest spacing, both leave a variance bias of about \qty{20}{\%} in magnitude. Inclination therefore reduces the wake interference at sufficient separation without eliminating it. It also has a practical cost, since the favourable configuration tilts the sensor body toward the wall and raises the minimum wall-normal distance accessible in a turbulent boundary layer.

The sensor body adds a third, asymmetric contribution to the angular response, since the wires lie on the top surface of the silicon arms. Comparison of the measured angular profiles with the 2D wake identifies a body-induced velocity bias of up to a few percent. 3D simulations of the body alone reproduce its sign and part of its magnitude, most clearly at low Reynolds number. The remaining disagreement at large incidence and high Reynolds number probably reflects separated flow around the body, which the steady simulations do not capture, and marks the limit of the present description.

For probe design, the thermal coupling is therefore described by a transferable dimensionless criterion, the critical P\'eclet number, and the wake and body effects by quantified bounds on the residual bias. The wake is the main constraint on this class of probe. Thermal isolation can be secured by the choice of separation, while the wake leaves a residual bias at any practical spacing. This bias acts most strongly on the fluctuation statistics that motivate dual-wire measurements.

Several refinements can be considered. The wake analysis rests on steady laminar simulations, which bound the mean deficit but cannot represent the turbulent broadening and meandering of the wake itself. Time-resolved simulations with a turbulent inflow, or measurements with probes of several separations in a turbulent boundary layer, would show how these effects change the mean and fluctuation biases. The synthetic turbulence reproduces only the first two moments of the velocity fluctuations, and using the joint velocity statistics of the DNS, including their skewness, would refine the guidance on the calibration angle. A scale-resolving simulation of the body would clarify the separation at large incidence that the steady simulations miss, and could make the body correction predictive. Finally, the criteria derived here are dimensionless in form, but they were established for a single wire cross-section and probe body. Applying them to other designs would test their generality.

The wake also opens another possibility. The deficit that biases the downstream reading depends on the local flow angle, so the tandem arrangement could serve as a two-component sensor, in the spirit of early wake-based direction-sensing probes~\cite{Walker1972, McConachie1976}. We have begun to explore this in a companion study~\cite{Dupuy2026}. The angular wake profiles reported here, and their dependence on separation and Reynolds number, provide the quantitative basis for such a reconstruction. The interference that limits the probe as a single-component instrument could thus give access to a second velocity component.

\section*{Acknowledgements}

This work was partly supported by the R\'egion Occitanie and the European Union within the Programme Occitanie FEDER-FSE+ 2021-2027 financing the MicroFlux project under the grant OCC002732-24001543.
With the aim of open access publication, the rights holders apply a CC-BY open access license to any article/manuscript accepted for publication (AAM) resulting from this submission.
During the preparation of this manuscript, the authors used AI tools to edit parts of the text. The authors reviewed, validated and critically assessed all AI-assisted outputs and take full responsibility for the content of the manuscript.

\appendix
\section{Measurements in a TBL}\label{app:validation}

\begin{figure}[tp]
    \centering
    \includegraphics{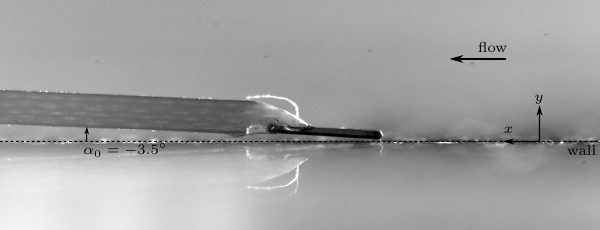}
    \caption{Side view of the dual micro-wire probe near the wall. The mounting incidence $\alpha_0\approx\qty{-3.5}{\degree}$ is measured relative to the wall.}\label{fig:tbl:z0}
\end{figure}

\begin{figure}[tp]
    \centering
    \includegraphics{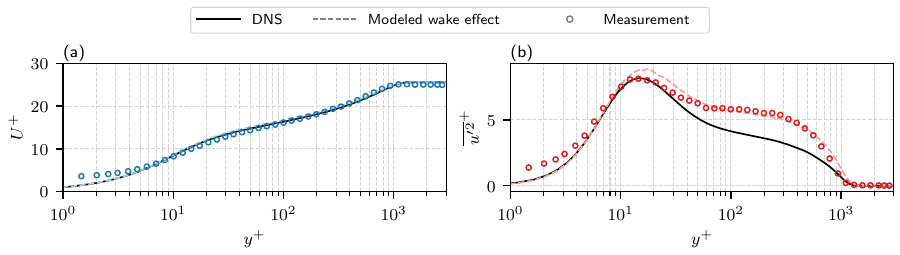}
    \caption{Boundary-layer profiles at $\Rey_\tau\approx1145$: (a) mean velocity $U^+$ and (b) streamwise variance $\overline{u'^2}^{\,+}$, against $y^+$. Solid line: DNS of~\cite{schlatter_assessment_2010}. Circles: measurements with the dual micro-wire probe ($s/d=80$, $\alpha_0\approx\qty{-3.5}{\degree}$). Dashed line: DNS with the predicted wake bias applied.}\label{fig:tbl:mean:var}
\end{figure}

The synthetic analysis of Section~\ref{sec:wake:on:stats} predicts that flow-angle fluctuations mainly bias the measured velocity variance, with a smaller effect on the mean. We test this prediction against a direct measurement with one of the present dual micro-wire probes, of separation $s=\qty{120}{\micro\meter}$ ($s/d=80$), operated in a turbulent boundary layer with only the downstream hot wire active.

The measurements use the flat-plate turbulent boundary layer of~\cite{baradel_micro-hot-wire_2024}, at a free-stream velocity $U_e\approx\qty{20}{\meter\per\second}$ and a friction velocity $u_\tau\approx\qty{1}{\meter\per\second}$, giving $\Rey_\tau\approx1145$. The probe is traversed through the layer at wall-normal positions spaced logarithmically in $y^+$. The hot wire is operated in constant-temperature mode at an overheat ratio of $0.6$. Signals are acquired at \qty{50}{\kilo\hertz} over \qty{10}{\s} per point with a 24-bit board (NI 9239). The probe is mounted upside down, with its wires facing the wall, so that they can approach it as closely as possible. It is mounted at a small incidence $\alpha_0\approx\qty{-3.5}{\degree}$, fixed by the assembly and measured from the side view of Figure~\ref{fig:tbl:z0}. The hot wire is calibrated in the uniform free stream, outside the boundary layer, at the same incidence $\alpha_0$. The calibration thus absorbs the wake deficit at $\alpha_0$, as assumed in Section~\ref{sec:wake:on:stats}.

Figure~\ref{fig:tbl:mean:var} compares the measured inner-scaled mean velocity and streamwise variance with the DNS of~\cite{schlatter_assessment_2010} at approximately matched $\Rey_\tau$. It also shows the DNS profiles with the wake bias predicted in Section~\ref{sec:wake:on:stats} applied, computed with the cross-section of the fabricated wires for the same separation and incidence. The measured mean profile departs only slightly from the DNS, whereas the variance shows a clear positive bias through the logarithmic region (of approximately 50\%), as expected for a negative incidence and small separation (Section~\ref{sec:wake:on:stats}). Spatial filtering cannot explain this bias, since $\ell_\mathrm{h}^+\approx4$ and filtering would in any case lower the variance. The predicted profiles reproduce both features. The model matches the measured variance bias closely across the logarithmic region and gives only a small bias on the mean. This measurement supports, on real data, the mechanism inferred from the synthetic analysis, in which the upstream-wire wake biases the measured statistics mainly through the variance.

\bibliographystyle{iopart-num}
\bibliography{references_preprint}

@article{schlatter_assessment_2010,
  title = {Assessment of direct numerical simulation data of turbulent boundary layers},
  volume = {659},
  ISSN = {1469-7645},
  DOI = {10.1017/s0022112010003113},
  url = {http://dx.doi.org/10.1017/s0022112010003113},
  journal = {Journal of Fluid Mechanics},
  publisher = {Cambridge University Press (CUP)},
  author = {Schlatter,  Philipp and \"{O}rl\"{u},  Ramis},
  year = {2010},
  month = jul,
  pages = {116–126}
}

@book{carslaw_conduction_1959,
  title     = {Conduction of Heat in Solids},
  author    = {Carslaw, H. S. and Jaeger, J. C.},
  edition   = {2nd},
  publisher = {Oxford University Press},
  address   = {Oxford},
  year      = {1959}
}

@article{ligrani_spatial_1987,
	title = {Spatial resolution and measurement of turbulence in the viscous sublayer using subminiature hot-wire probes},
	volume = {5},
	issn = {1432-1114},
	url = {https://doi.org/10.1007/BF00264405},
	doi = {10.1007/BF00264405},
	language = {en},
	number = {6},
	urldate = {2025-04-23},
	journal = {Experiments in Fluids},
	author = {Ligrani, P. M. and Bradshaw, P.},
	month = nov,
	year = {1987},
	pages = {407--417}
}

@inproceedings{Dupuy2026,
  doi = {10.60711/AERO2026.20260320.996810686090518},
  url = {https://www.3af-aerodynamics.com/images/DOI/AERO2026/DocFinal-8-996-.pdf},
  author = {Dupuy,  Thibaut and L{\'e}on, Olivier and Baradel, Baptiste and Ahmad, Khaled and Giani, Alain},
  title = {A micro-scale dual-wire probe for two-component velocity measurements in turbulent flows},
  booktitle = {60th 3AF International Conference on Applied Aerodynamics (AERO2026)},
  publisher = {3af-aerodynamics},
  year = {2026}
}

@article{Ko1971,
  title = {Interference {{Effect}} of {{Hot Wires}}},
  author = {Ko, N. W. M. and Davies, P. O. A. L.},
  year = {1971},
  month = feb,
  journal = {IEEE Transactions on Instrumentation and Measurement},
  volume = {IM-20},
  number = {1},
  pages = {76--78},
  issn = {1557-9662},
  url = {http://dx.doi.org/10.1109/TIM.1971.5570751},
  doi = {10.1109/TIM.1971.5570751},
  urldate = {2025-01-13}
}

@article{McConachie1976,
  title = {Measurement of Turbulence Close to a Wall with Temperature Wake Sensing Probes},
  author = {McConachie, P J and Bullock, K J},
  year = {1976},
  month = oct,
  journal = {Journal of Physics E: Scientific Instruments},
  volume = {9},
  number = {10},
  pages = {862--868},
  issn = {0022-3735},
  doi = {10.1088/0022-3735/9/10/023},
  url = {http://dx.doi.org/10.1088/0022-3735/9/10/023},
  urldate = {2025-01-15},
  langid = {english}
}

@article{Walker1972,
  title = {Measurement of Longitudinal and Normal Velocity Fluctuations by Sensing the Temperature Downstream of a Hot Wire},
  author = {Walker, T B and Bullock, K J},
  year = {1972},
  month = dec,
  journal = {Journal of Physics E: Scientific Instruments},
  volume = {5},
  number = {12},
  pages = {1173--1178},
  issn = {0022-3735},
  doi = {10.1088/0022-3735/5/12/013},
  url = {http://dx.doi.org/10.1088/0022-3735/5/12/013},
  urldate = {2025-01-15},
  langid = {english}
}

@article{Comte-Bellot1971,
  title = {On {{Aerodynamic Disturbances Caused}} by {{Single Hot-Wire Probes}}},
  author = {{Comte-Bellot}, G. and Strohl, A. and Alcaraz, E.},
  year = {1971},
  month = dec,
  journal = {Journal of Applied Mechanics},
  volume = {38},
  number = {4},
  pages = {767--774},
  issn = {0021-8936},
  url = {http://dx.doi.org/10.1115/1.3408953},
  doi = {10.1115/1.3408953},
  urldate = {2025-04-23}
}

@article{Strohl1973,
  title = {Aerodynamic {{Effects Due}} to {{Configuration}} of {{X-Wire Anemometers}}},
  author = {Strohl, A. and {Comte-Bellot}, G.},
  year = {1973},
  month = sep,
  journal = {Journal of Applied Mechanics},
  volume = {40},
  number = {3},
  pages = {661--667},
  issn = {0021-8936},
  url = {http://dx.doi.org/10.1115/1.3423069},
  doi = {10.1115/1.3423069},
  urldate = {2025-04-23}
}

@inproceedings{kunkel_nstap_2006,
  title = {Development of NSTAP: Nanoscale Thermal Anemometry Probe},
  url = {http://dx.doi.org/10.2514/6.2006-3718},
  DOI = {10.2514/6.2006-3718},
  booktitle = {36th AIAA Fluid Dynamics Conference and Exhibit},
  publisher = {American Institute of Aeronautics and Astronautics},
  author = {Kunkel,  Gary and Arnold,  Craig and Smits,  Alexander},
  year = {2006},
  month = {June}
}

@article{fan_nanoscale_2015,
  title = {Nanoscale sensing devices for turbulence measurements},
  volume = {56},
  ISSN = {1432-1114},
  url = {http://dx.doi.org/10.1007/s00348-015-2000-0},
  DOI = {10.1007/s00348-015-2000-0},
  number = {7},
  journal = {Experiments in Fluids},
  publisher = {Springer Science and Business Media LLC},
  author = {Fan,  Y. and Arwatz,  G. and Van Buren,  T. W. and Hoffman,  D. E. and Hultmark,  M.},
  year = {2015},
  month = {June}
}

@article{fu_xnstap_2019,
  title = {Design and validation of a nanoscale cross-wire probe (X-NSTAP)},
  volume = {60},
  ISSN = {1432-1114},
  url = {http://dx.doi.org/10.1007/s00348-019-2743-0},
  DOI = {10.1007/s00348-019-2743-0},
  number = {6},
  journal = {Experiments in Fluids},
  publisher = {Springer Science and Business Media LLC},
  author = {Fu,  Matthew K. and Fan,  Yuyang and Hultmark,  Marcus},
  year = {2019},
  month = {May}
}

@article{brunier-coulin_thermal_2023,
  title = {Thermal response of a nanoscale hot-wire in subsonic and supersonic flows},
  volume = {64},
  ISSN = {1432-1114},
  url = {http://dx.doi.org/10.1007/s00348-022-03545-z},
  DOI = {10.1007/s00348-022-03545-z},
  number = {1},
  journal = {Experiments in Fluids},
  publisher = {Springer Science and Business Media LLC},
  author = {Brunier-Coulin,  Florian and Barros,  Diogo C. and Piqué,  Alexander and Hultmark,  Marcus and Dupont,  Pierre},
  year = {2022},
  month = {Dec}
}

@article{gunady_geometric_2025,
  title = {Geometric sensitivity of the NSTAP},
  volume = {66},
  ISSN = {1432-1114},
  url = {http://dx.doi.org/10.1007/s00348-025-03983-5},
  DOI = {10.1007/s00348-025-03983-5},
  number = {3},
  journal = {Experiments in Fluids},
  publisher = {Springer Science and Business Media LLC},
  author = {Gunady,  Ian E. and Ding,  Liuyang and Hultmark,  Marcus and Smits,  Alexander J.},
  year = {2025},
  month = {Feb}
}

@article{adrian_aerodynamic_1984,
  title = {Aerodynamic disturbances of hot-wire probes and directional sensitivity},
  volume = {17},
  ISSN = {0022-3735},
  url = {http://dx.doi.org/10.1088/0022-3735/17/1/012},
  DOI = {10.1088/0022-3735/17/1/012},
  number = {1},
  journal = {Journal of Physics E: Scientific Instruments},
  publisher = {IOP Publishing},
  author = {Adrian,  R J and Johnson,  R E and Jones,  B G and Merati,  P and Tung,  A T -C},
  year = {1984},
  month = {Jan},
  pages = {62–71}
}

@article{bottcher_flowfield_1985,
  title = {Investigation of the flowfield immediately upstream of a hot film probe},
  volume = {3},
  ISSN = {1432-1114},
  url = {http://dx.doi.org/10.1007/BF00265104},
  DOI = {10.1007/bf00265104},
  number = {4},
  journal = {Experiments in Fluids},
  publisher = {Springer Science and Business Media LLC},
  author = {B\"{o}ttcher,  J. and Marschall,  E. and Johnson,  G.},
  year = {1985},
  month = {July},
  pages = {215–220}
}

@article{hutchins_direct_2015,
	title = {A direct measure of the frequency response of hot-wire anemometers: temporal resolution issues in wall-bounded turbulence},
	volume = {56},
	issn = {0723-4864, 1432-1114},
	shorttitle = {A direct measure of the frequency response of hot-wire anemometers},
	url = {http://link.springer.com/10.1007/s00348-014-1856-8},
	doi = {10.1007/s00348-014-1856-8},
	language = {en},
	number = {1},
	urldate = {2022-05-31},
	journal = {Experiments in Fluids},
	author = {Hutchins, N. and Monty, J. P. and Hultmark, M. and Smits, A. J.},
	month = jan,
	year = {2015},
	pages = {18}
}

@article{le-the_fabrication_2021,
	title = {Fabrication of freestanding {Pt} nanowires for use as thermal anemometry probes in turbulence measurements},
	volume = {7},
	issn = {2055-7434},
	url = {http://www.nature.com/articles/s41378-021-00255-0},
	doi = {10.1038/s41378-021-00255-0},
	language = {en},
	number = {1},
	urldate = {2021-05-20},
	journal = {Microsystems \& Nanoengineering},
	author = {Le-The, Hai and Küchler, Christian and van den Berg, Albert and Bodenschatz, Eberhard and Lohse, Detlef and Krug, Dominik},
	month = dec,
	year = {2021},
	pages = {28}
}

@article{vallikivi_fabrication_2014,
	title = {Fabrication and {Characterization} of a {Novel} {Nanoscale} {Thermal} {Anemometry} {Probe}},
	volume = {23},
	issn = {1057-7157, 1941-0158},
	url = {http://ieeexplore.ieee.org/document/6732906/},
	doi = {10.1109/JMEMS.2014.2299276},
	language = {en},
	number = {4},
	urldate = {2021-04-14},
	journal = {Journal of Microelectromechanical Systems},
	author = {Vallikivi, Margit and Smits, Alexander J.},
	month = aug,
	year = {2014},
	pages = {899--907}
}

@article{bailey_turbulence_2010,
	title = {Turbulence measurements using a nanoscale thermal anemometry probe},
	volume = {663},
	issn = {0022-1120, 1469-7645},
	url = {https://www.cambridge.org/core/product/identifier/S0022112010003447/type/journal_article},
	doi = {10.1017/S0022112010003447},
	language = {en},
	urldate = {2021-04-14},
	journal = {Journal of Fluid Mechanics},
	author = {Bailey, Sean C. C. and Kunkel, Gary J. and Hultmark, Marcus and Vallikivi, Margit and Hill, Jeffrey P. and Meyer, Karl A. and Tsay, Candice and Arnold, Craig B. and Smits, Alexander J.},
	month = nov,
	year = {2010},
	pages = {160--179}
}

@article{hutchins_hot-wire_2009,
	title = {Hot-wire spatial resolution issues in wall-bounded turbulence},
	volume = {635},
	issn = {0022-1120, 1469-7645},
	url = {https://www.cambridge.org/core/product/identifier/S0022112009007721/type/journal_article},
	doi = {10.1017/S0022112009007721},
	language = {en},
	urldate = {2021-04-14},
	journal = {Journal of Fluid Mechanics},
	author = {Hutchins, N. and Nickels, T. B. and Marusic, I. and Chong, M. S.},
	month = sep,
	year = {2009},
	pages = {103--136}
}

@article{baradel_micro-hot-wire_2024,
	title = {A micro-hot-wire anemometry probe with elongated stubs for turbulent boundary layer measurements},
	volume = {65},
	issn = {0723-4864, 1432-1114},
	url = {https://link.springer.com/10.1007/s00348-024-03871-4},
	doi = {10.1007/s00348-024-03871-4},
	language = {en},
	number = {9},
	urldate = {2024-09-02},
	journal = {Experiments in Fluids},
	author = {Baradel, Baptiste and Giani, Alain and Méry, Fabien and Combette, Philippe and Léon, Olivier},
	month = sep,
	year = {2024},
	pages = {133}
}

@inproceedings{baradel_micro_2021,
	address = {Paris, France},
	title = {Micro thermal anemometer (µ{TA}) for turbulence measurement: development, fabrication and characterization},
	isbn = {978-1-6654-0230-9},
	shorttitle = {Micro thermal anemometer (µ{TA}) for turbulence measurement},
	url = {https://ieeexplore.ieee.org/document/9568498/},
	doi = {10.1109/DTIP54218.2021.9568498},
	language = {en},
	booktitle = {2021 {Symposium} on {Design}, {Test}, {Integration} \& {Packaging} of {MEMS} and {MOEMS} ({DTIP})},
	publisher = {IEEE},
	author = {Baradel, Baptiste and L{\'e}on, Olivier and Giani, Alain and Combette, Philippe and Mery, Fabien},
	month = aug,
	year = {2021},
	pages = {01--06}
}

@article{chamard_simulation_2023,
	title = {Simulation and {Testing} of a {Family} of {Calorimetric} {Wall} {Shear} {Stress} {Microsensors}},
	volume = {23},
	issn = {1530-437X, 1558-1748, 2379-9153},
	url = {https://ieeexplore.ieee.org/document/10304578/},
	doi = {10.1109/JSEN.2023.3327818},
	number = {24},
	urldate = {2024-01-16},
	journal = {IEEE Sensors Journal},
	author = {Chamard, Léo and Giehler, Julian and Weiss, Julien and Combette, Philippe and Giani, Alain},
	month = dec,
	year = {2023},
	pages = {30154--30162}
}

@inproceedings{ahmad_aerothermal_2025,
	address = {Split, Croatia},
	title = {Aerothermal coupling in dual-micro-wire probe: {A} comprehensive study of wake effect and thermal interactions},
	copyright = {https://doi.org/10.15223/policy-029},
	isbn = {978-1-6654-7794-9},
	shorttitle = {Aerothermal coupling in dual-micro-wire probe},
	url = {https://ieeexplore.ieee.org/document/11099165/},
	doi = {10.1109/DTIP66728.2025.11099165},
	urldate = {2025-09-01},
	booktitle = {2025 {Symposium} on {Design}, {Test}, {Integration} and {Packaging} of {MEMS}/{MOEMS} ({DTIP})},
	publisher = {IEEE},
	author = {Ahmad, Khaled and Baradel, Baptiste and Léon, Olivier and Dupuy, Thibaut and Combette, Philippe and Giani, Alain},
	month = jun,
	year = {2025},
	pages = {1--5}
}

@book{bruun_hot-wire_1995,
	address = {Oxford, UK},
	title = {Hot-{Wire} {Anemometry}: {Principles} and {Signal} {Analysis}},
	isbn = {0-19-856414-5},
	publisher = {Oxford University Press},
	author = {Bruun, H. H.},
	year = {1995}
}

@book{pope_turbulent_2000,
	edition = {1},
	title = {Turbulent {Flows}},
	copyright = {https://www.cambridge.org/core/terms},
	isbn = {978-1-316-17947-5 978-0-521-59125-6 978-0-521-59886-6},
	url = {https://www.cambridge.org/core/product/identifier/9781316179475/type/book},
	doi = {10.1017/CBO9781316179475},
	urldate = {2026-01-28},
	publisher = {Cambridge University Press},
	author = {Pope, Stephen B.},
	month = aug,
	year = {2000}
}

@article{vukoslavcevi_simultaneous_2002,
	title = {The simultaneous measurement of velocity and temperature in heated turbulent air flow using thermal anemometry},
	volume = {13},
	issn = {0957-0233},
	url = {https://iopscience.iop.org/article/10.1088/0957-0233/13/10/315},
	doi = {10.1088/0957-0233/13/10/315},
	number = {10},
	urldate = {2026-01-28},
	journal = {Measurement Science and Technology},
	author = {Vukoslavcevi, Petar V and Wallace, James M},
	month = oct,
	year = {2002},
	pages = {1615--1624}
}

@article{vukoslavcevic_testing_2005,
	title = {Testing of a hot- and cold-wire probe to measure simultaneously the speed and temperature in supercritical {CO2} flow},
	volume = {39},
	copyright = {http://www.springer.com/tdm},
	issn = {0723-4864, 1432-1114},
	url = {http://link.springer.com/10.1007/s00348-005-0002-z},
	doi = {10.1007/s00348-005-0002-z},
	language = {en},
	number = {4},
	urldate = {2026-01-28},
	journal = {Experiments in Fluids},
	author = {Vukoslavčević, Petar V. and Radulović, Ivana M. and Wallace, James M.},
	month = oct,
	year = {2005},
	pages = {703--711}
}

@article{xia_high-fidelity_2025,
	title = {High-fidelity simultaneous measurements of velocity and temperature fluctuations using a dual-wire sensor within thermal boundary layers},
	volume = {36},
	issn = {0957-0233, 1361-6501},
	url = {https://iopscience.iop.org/article/10.1088/1361-6501/adc9d4},
	doi = {10.1088/1361-6501/adc9d4},
	number = {5},
	urldate = {2026-01-28},
	journal = {Measurement Science and Technology},
	author = {Xia, Y and Rowin, W Abu and Deshpande, R and Marusic, I and Hutchins, N},
	month = may,
	year = {2025},
	pages = {055302}
}

@article{tsuji_turbulence_1988,
	title = {Turbulence measurements in a natural convection boundary layer along a vertical flat plate},
	volume = {31},
	copyright = {https://www.elsevier.com/tdm/userlicense/1.0/},
	issn = {00179310},
	url = {https://linkinghub.elsevier.com/retrieve/pii/0017931088901202},
	doi = {10.1016/0017-9310(88)90120-2},
	language = {en},
	number = {10},
	urldate = {2026-07-21},
	journal = {International Journal of Heat and Mass Transfer},
	author = {Tsuji, T. and Nagano, Y.},
	month = oct,
	year = {1988},
	pages = {2101--2111}
}

@article{hishida_simultaneous_1978,
	title = {Simultaneous {Measurements} of {Velocity} and {Temperature} in {Nonisothermal} {Flows}},
	volume = {100},
	issn = {0022-1481, 1528-8943},
	url = {https://asmedigitalcollection.asme.org/heattransfer/article/100/2/340/428516/Simultaneous-Measurements-of-Velocity-and},
	doi = {10.1115/1.3450806},
	language = {en},
	number = {2},
	urldate = {2026-07-21},
	journal = {Journal of Heat Transfer},
	author = {Hishida, M. and Nagano, Y.},
	month = may,
	year = {1978},
	pages = {340--345}
}

@article{tsuji_characteristics_1988,
	title = {Characteristics of a turbulent natural convection boundary layer along a vertical flat plate},
	volume = {31},
	copyright = {https://www.elsevier.com/tdm/userlicense/1.0/},
	issn = {00179310},
	url = {https://linkinghub.elsevier.com/retrieve/pii/0017931088902840},
	doi = {10.1016/0017-9310(88)90284-0},
	language = {en},
	number = {8},
	urldate = {2026-07-21},
	journal = {International Journal of Heat and Mass Transfer},
	author = {Tsuji, T. and Nagano, Y.},
	month = aug,
	year = {1988},
	pages = {1723--1734}
}

@article{hishida_structure_1979,
	title = {Structure of {Turbulent} {Velocity} and {Temperature} {Fluctuations} in {Fully} {Developed} {Pipe} {Flow}},
	volume = {101},
	issn = {0022-1481, 1528-8943},
	url = {https://asmedigitalcollection.asme.org/heattransfer/article/101/1/15/413047/Structure-of-Turbulent-Velocity-and-Temperature},
	doi = {10.1115/1.3450908},
	language = {en},
	number = {1},
	urldate = {2026-07-21},
	journal = {Journal of Heat Transfer},
	author = {Hishida, M. and Nagano, Y.},
	month = feb,
	year = {1979},
	pages = {15--22}
}

@article{antonia_correlation_1988,
	title = {Correlation between the longitudinal velocity fluctuation and temperature fluctuation in the near-wall region of a turbulent boundary layer},
	volume = {31},
	copyright = {https://www.elsevier.com/tdm/userlicense/1.0/},
	issn = {00179310},
	url = {https://linkinghub.elsevier.com/retrieve/pii/0017931088901305},
	doi = {10.1016/0017-9310(88)90130-5},
	language = {en},
	number = {4},
	urldate = {2026-07-21},
	journal = {International Journal of Heat and Mass Transfer},
	author = {Antonia, R.A. and Krishnamoorthy, L.V. and Fulachier, L.},
	month = apr,
	year = {1988},
	pages = {723--730}
}

@article{xia_investigation_2022,
	title = {Investigation of cold-wire spatial and temporal resolution issues in thermal turbulent boundary layers},
	volume = {94},
	issn = {0142727X},
	url = {https://linkinghub.elsevier.com/retrieve/pii/S0142727X22000017},
	doi = {10.1016/j.ijheatfluidflow.2022.108926},
	language = {en},
	urldate = {2022-05-04},
	journal = {International Journal of Heat and Fluid Flow},
	author = {Xia, Yu and Abu Rowin, Wagih and Jelly, Thomas and Marusic, Ivan and Hutchins, Nicholas},
	month = apr,
	year = {2022},
	pages = {108926}
}

@article{smits_response_1978,
	title = {The response to temperature fluctuations of a constant-current hot-wire anemometer},
	volume = {11},
	issn = {0022-3735},
	url = {https://iopscience.iop.org/article/10.1088/0022-3735/11/9/012},
	doi = {10.1088/0022-3735/11/9/012},
	language = {en},
	number = {9},
	urldate = {2022-06-14},
	journal = {Journal of Physics E: Scientific Instruments},
	author = {Smits, A J and Perry, A E and Hoffmann, P H},
	month = sep,
	year = {1978},
	pages = {909--914}
}

@article{wyngaard_spatial_1971,
	title = {Spatial {Resolution} of a {Resistance} {Wire} {Temperature} {Sensor}},
	volume = {14},
	issn = {00319171},
	url = {https://aip.scitation.org/doi/10.1063/1.1693718},
	doi = {10.1063/1.1693718},
	language = {en},
	number = {9},
	urldate = {2022-06-14},
	journal = {Physics of Fluids},
	author = {Wyngaard, J. C.},
	year = {1971},
	pages = {2052}
}

@article{krishnamoorthy_temperature-dissipation_1987,
	title = {Temperature-dissipation measurements in a turbulent boundary layer},
	volume = {176},
	copyright = {https://www.cambridge.org/core/terms},
	issn = {0022-1120, 1469-7645},
	url = {https://www.cambridge.org/core/product/identifier/S0022112087000661/type/journal_article},
	doi = {10.1017/S0022112087000661},
	language = {en},
	urldate = {2026-07-22},
	journal = {Journal of Fluid Mechanics},
	author = {Krishnamoorthy, L. V. and Antonia, R. A.},
	month = mar,
	year = {1987},
	pages = {265--281}
}

\end{document}